\documentclass[12pt]{iopart}

\usepackage{graphicx,xcolor}
\expandafter\let\csname equation*\endcsname\relax
\expandafter\let\csname endequation*\endcsname\relax
\usepackage{amsmath, amsthm, amssymb}
\UseRawInputEncoding

\usepackage{ulem}
\usepackage{booktabs}
\usepackage[caption=false]{subfig} 
\usepackage{dcolumn}
\usepackage{bm}
\usepackage[utf8]{inputenc}
\usepackage[T1]{fontenc}
\usepackage{mathptmx}
\usepackage{etoolbox}
\usepackage{hyperref}
\usepackage{titlesec}
\titleformat*{\subsection}{\normalfont\small\bfseries}
\usepackage{txfonts}
\hypersetup{hypertex=true,
	colorlinks=true,
	linkcolor=blue,
	anchorcolor=blue,
	citecolor=blue}

\DeclareUnicodeCharacter{2009}{\,}
\renewcommand{\thesection}{\arabic{section}}
\renewcommand{\thesubsection}{\thesection.\arabic{subsection}}
\renewcommand{\thesubsubsection}{\thesubsection.\arabic{subsubsection}}

\begin{document}


\title{Influence of wall geometry on vertical displacement events}

\author{Jianliang Zheng$^{1,2}$, Ping Zhu$^{1,2,3,\ast}$, and Haolong Li$^{4}$}
\address{$^{1}$ School of Physics, Huazhong University of Science and Technology, Wuhan 430074, People’s Republic of China}

\address{$^{2}$ State Key Laboratory of Advanced Electromagnetic Technology, International Joint Research Laboratory of Magnetic Confinement Fusion and Plasma Physics, School of Electrical and Electronic Engineering, Huazhong University of Science and Technology, Wuhan 430074, People’s Republic of China}

\address{$^{3}$ Department of Nuclear Engineering and Engineering Physics, University of Wisconsin-Madison, Madison, WI 53706, United States of America}

\address{$^{4}$ School of Fusion Science and Engineering, Hefei University of Technology, Hefei 230009, People’s Republic of China}

\address{$^{\ast}$ Author to whom any correspondence should be addressed.}
\ead{zhup@hust.edu.cn}



\begin{abstract}
	

Vertical displacement events (VDEs) can generate significant halo currents and electromagnetic loads on tokamak structures. We investigate the influence of resistive-wall geometry on free-drift VDEs using nonlinear resistive-MHD simulations with NIMROD. Axisymmetric and three-dimensional simulations are performed for rounded-rectangular, semicircular, and D-shaped walls with approximately equal enclosed areas. The initial evolution of the plasma thermal energy and magnetic-axis position is similar for the three geometries. Differences become more apparent during the nonlinear phase, when non-axisymmetric perturbations accelerate thermal-energy loss, vertical displacement, and plasma-current decay. In the three-dimensional simulations, the plasma current decays to nearly zero at approximately 17, 19, and 24 ms for the semicircular, rounded-rectangular, and D-shaped walls, respectively. The semicircular wall experiences the largest halo-current and resultant-force peaks, reaching 253 kA and 3.825 kN. The corresponding peak forces for the rounded-rectangular and D-shaped walls are 0.879 and 1.709 kN. The rounded-rectangular wall has the smallest peak resultant force but the largest sampled vertical force-density perturbation. The corresponding sampled maximum for the D-shaped wall is approximately 31\% lower, although non-axisymmetric activity persists for a longer period.

\end{abstract}

\maketitle

\section{\label{sec:level1}Introduction}

Elongated plasma in tokamaks is intrinsically susceptible to the axisymmetric vertical instability, in which a small displacement of the plasma column can grow into vertical displacement events (VDEs) when the restoring capability of the passive and active control systems is insufficient~\cite{Wesson2011, Hofmann1990,Portone2005,Albanese1989,Jardin1982,Qiu2016,Yuan2013,Guo2012}. During a VDE, the plasma moves toward the surrounding conducting structures while its thermal energy and current are rapidly redistributed or lost. The associated eddy currents, halo currents, and electromagnetic forces can produce severe localized loads on the vacuum vessel, divertor, and plasma-facing components. Reliable prediction of the VDE trajectory, quench time scales, current paths, and wall loads is therefore essential for disruption protection and structural design in present and future tokamaks.

The engineering significance of this problem increases with plasma current, elongation, stored energy, and device size. Conducting structures must simultaneously provide passive stabilization and withstand the transient loads generated when the plasma approaches or contacts the wall. Their geometry is therefore involved in both sides of the problem: it modifies the electromagnetic boundary condition that governs plasma motion and determines how induced currents and stresses are distributed through the structure. Electromagnetic and structural analyses for ITER, K-DEMO, Alcator C-Mod, EAST, and other devices have shown that induced-current paths, component segmentation, and load transfer can strongly affect both global and localized disruption loads~\cite{Testoni2013,Miki2001,Kwon2023,Villone2015,Doody2013,Doody2014,Cocilovo2020,Akaslompolo2015}. Experimental and numerical studies further demonstrate that halo currents can make an important contribution to vessel forces and local force-density peaks~\cite{Chen2014,Clauser2019}. Underestimating three-dimensional or localized loading may lead to inadequate support design, fatigue margins, or disruption-load envelopes, whereas an overly conservative load assumption can impose unnecessary mass and geometric constraints. A physics-based assessment of wall-shape effects is thus relevant not only to VDE analysis but also to vessel-contour selection, reinforcement layout, component segmentation, and the design of disruption-mitigation and vertical-control strategies.

VDEs are inherently subjects to influence from the plasma-wall coupling. Standard magnetohydrodynamic (MHD) stability theory, toroidal-current models, and reduced descriptions of vertical motion provide the theoretical basis for understanding the plasma response to surrounding conductors~\cite{Zohm2015,Essen2013,Pfefferle2018Algebraic,Kiramov2017}. Nonlinear axisymmetric calculations show that boundary conditions, edge thermal transport, wall resistivity, and wall geometry can materially change the vertical-displacement time scale and plasma-wall current path~\cite{Bunkers2020,Clauser2021}. Linear and nonlinear code comparisons have also established reference cases for the axisymmetric mode and for full VDE evolution~\cite{Banerjee2024,Krebs2020,Artola2021}.
More recently, nonlinear three-dimensional simulations and coupled plasma-conductor approaches have demonstrated that non-axisymmetric magnetic perturbations, halo-current asymmetries, and sideways forces can materially alter disruption loads~\cite{Li2024,Sovinec2019,Pfefferle2018M3DC1,Villone2013,Isernia2023,Strauss2013,Roccella2016}. These developments show that an axisymmetric description alone is insufficient once magnetic islands overlap, flux surfaces become stochastic, and the plasma establishes three-dimensional current paths to the wall.

Despite these progress, the role of the wall cross-sectional geometry has received comparatively less systematic attention in fully nonlinear, non-axisymmetric VDE simulations. Wall shape simultaneously determines the free space available for vertical motion, the location and curvature of first contact, the distribution of wall-induced currents, and the spatial concentration of electromagnetic loads. Consequently, changing the wall geometry may alter several VDE metrics in different and even competing ways: it may delay wall contact while prolonging non-axisymmetric activity, enhance halo current while reducing the net force, or decrease the wall-integrated load while retaining large local force-density gradients. A controlled comparison is therefore required in which the plasma equilibrium, transport parameters, wall resistivity, numerical resolution, and enclosed wall area are held fixed while only the wall contour and toroidal dimensionality are varied.

In this work, nonlinear resistive-MHD simulations are performed with the NIMROD code to quantify the effects of wall geometry and three-dimensionality on free-drift VDEs. The initial equilibrium is reconstructed from EAST discharge \#71230 at 4800 ms. Three thin resistive-wall contours are considered: a rounded-rectangular wall used as the reference configuration, a transitional semicircular wall with sharp corners, and a simplified but smooth D-shaped wall that more closely follows the EAST vacuum-vessel contour. Their enclosed areas differ by less than 5\%, thereby limiting the influence of trivial area variations. For each geometry, an axisymmetric calculation retaining only the toroidal mode $n_\phi = 0$ is compared with a three-dimensional calculation retaining $n_\phi = 0-10$. The analysis considers the evolution of total internal energy and plasma current, magnetic-axis motion, modal kinetic and magnetic energies, halo current, wall-integrated force components, and the poloidal-toroidal distribution of the force density.

The results demonstrate that the wall geometry has only a limited effect during the early phase, when the plasma remains sufficiently far from the wall, but becomes decisive during the nonlinear approach and contact phases. Three-dimensional perturbations accelerate energy loss and vertical motion, produce multi-stage halo-current evolution, and introduce finite horizontal wall forces and strongly localized load patterns. At the same time, the three wall shapes exhibit distinct trade-offs among VDE duration, halo-current amplitude, total force, and local force concentration. These findings establish wall geometry as an active element of VDE dynamics rather than a passive boundary detail and provide a basis for assessing plasma stability and structural loading within a common self-consistent framework.

The remainder of this paper is organized as follows. Section \ref{sec:level2} describes the nonlinear MHD model, the EAST-based equilibrium, the thin resistive-wall treatment, and the simulation matrix. Section \ref{sec:level3} compares the plasma evolution, magnetic-axis trajectories, and halo currents in the axisymmetric and three-dimensional simulations. The toroidal mode energies, electromagnetic wall forces, and local force-density distributions are then examined for the three-dimensional cases. Section \ref{sec:level4} summarizes the principal conclusions and discusses their implications for VDE modeling and wall design.

\section{\label{sec:level2}Simulation model and setup}

This study conducts numerical simulations using the nonlinear resistive-MHD code NIMROD ~\cite{Sovinec2004}. The NIMROD code employs a two-dimensional finite element method combined with a toroidal Fourier expansion, enabling efficient treatment of toroidally non-axisymmetric physical processes. It has been successfully applied in a series of investigations on vertical displacement events in tokamaks ~\cite{Bunkers2020,Banerjee2024,Sovinec2019,Sovinec2004}. In this section, the physical model, initial equilibrium and computational mesh, resistive wall model with three wall geometries, simulation dimensionality settings, boundary conditions, as well as key numerical parameters and diagnostic methods, are described in detail.

\subsection{\label{sec:level21}Physical model}

The single-fluid full-MHD equations implemented in NIMROD are given as follows~\cite{Sovinec2004}:
\begin{align}
	\frac{\partial n}{\partial t}+\nabla \cdot(n \mathbf{V}) & =\nabla \cdot\left(D_n \nabla n\right),
	\label{eq1} \\
	m n\left(\frac{\partial}{\partial t}+\mathbf{V} \cdot \nabla\right) \mathbf{V} & =\mathbf{J} \times \mathbf{B}-\nabla(2 n T)-\nabla \cdot \mathbf{\Pi}, 
	\label{eq2} \\
	\frac{n}{\Gamma-1}\left(\frac{\partial}{\partial t}+\mathbf{V} \cdot \nabla\right) T & =-n T \nabla \cdot \mathbf{V}-\nabla \cdot \mathbf{q},  \label{eq3}\\
	\frac{\partial \mathbf{B}}{\partial t} & =-\nabla \times \mathbf{E}, 
	\label{eq4} \\
	\mathbf{E} & =-\mathbf{V} \times \mathbf{B}+\eta \mathbf{J}, 
	\label{eq5} \\
	\mu_0 \mathbf{J} & =\nabla \times \mathbf{B}, 
	\label{eq6}
\end{align}
where $n$ is the plasma number density with the assumption $n_i=n_e=n$, $\mathbf{V}$ is the plasma center-of-mass velocity, $m$ is the ion mass, $\mathbf{J}$ is the current density, $\mathbf{B}$ is the magnetic flux density, $T$ is the plasma temperature with the assumption $T_i=T_e=T$, and the total pressure is given by $P=2 n T$. The adiabatic index is taken as $\Gamma= 5 / 3$. The term $D_n \nabla n$ on the right-hand side of Eq. \eqref{eq1} mainly provides numerical smoothing of the density field, with the coefficient set to $D_n=1.0 \mathrm{~m}^2 / \mathrm{s}$, whose influence on the physical results is negligible~\cite{Sovinec2019,Sovinec2004}.

The resistivity adopts the Spitzer model $\eta=\eta_0\left(T_0 / T\right)^{3 / 2}$, where $T_0$ is the initial temperature at the magnetic axis. The viscous stress tensor takes the isotropic form $\mathbf{\Pi}=-\rho \nu_{\text {kin }} \nabla \mathbf{V}$, with $\nu_{\text {kin }}$ being the kinematic viscosity coefficient. Thermal transport is modeled anisotropically, and the heat flux density $\mathbf{q}$ is expressed as:
\begin{equation}
	\mathbf{q}=-n\left[\left(\chi_{\|}-\chi_{\perp}\right) \hat{b} \hat{b} \cdot \nabla T+\chi_{\perp} \nabla T\right], 
	\label{eq7}
\end{equation}
where $\hat{b}=\mathbf{B} /|\mathbf{B}|$ is the unit vector along the magnetic field, and $\chi_{\|}$ and $\chi_{\perp}$ are the transport coefficients parallel and perpendicular to the magnetic field, respectively. Based on the findings from previous non-axisymmetric VDE simulations~\cite{Li2024}, the formation of magnetic islands and the stochasticization of magnetic surfaces induced by non-axisymmetric perturbations are most pronounced under the condition $\chi_{\|} / \chi_{\perp}=10^5$. This ratio is fixed in the present study.

\subsection{\label{sec:level22}Numerical scheme}

The computational domain is divided into two subdomains, namely the inner and outer regions. The inner subdomain covers the plasma region and the adjacent inner vacuum region, while the outer subdomain covers the external vacuum region and external active poloidal coils. The two subdomains are separated by a thin wall of finite resistivity, as illustrated in Fig. \ref{resistive_wall_model}. In the NIMROD discretization scheme, the poloidal cross-section is represented by a 2D quadrilateral spectral-element mesh, and the toroidal direction is treated by a Fourier expansion.

The effect of the resistive wall in NIMROD is described via the thin-wall approximation~\cite{Sovinec2014}. Under this approximation, the evolution of the normal component of the magnetic field as it penetrates the resistive wall satisfies:
\begin{equation}
	\frac{\partial(\mathbf{B} \cdot \hat{n})}{\partial t}=-\hat{n} \cdot \nabla \times\left[\nu_w \hat{n} \times \Delta \mathbf{B}\right],
	\label{eq8}
\end{equation}
where $\hat{n}$ is the unit normal vector to the wall surface, $\Delta \mathbf{B}=\mathbf{B}^{\mathrm{out}}-\mathbf{B}^{\mathrm{in}}$ is the jump in the magnetic field across the wall, and $\nu_w \equiv \eta_w /\left(\mu_0 \Delta_w\right)$ denotes the ratio of the wall magnetic diffusivity to its thickness, also referred to as the "resistive wall velocity". This parameter is fixed at $\nu_w=1.0 \times 10^{-4} \mathrm{~m} / \mathrm{s}$ as shown in Tab. \ref{tab:equilibrium_params}. The inner subdomain evolves the complete MHD Eq. \eqref{eq1}-\eqref{eq6}, while the outer subdomain only evolves the magnetic diffusion equation $\partial \mathbf{B} / \partial t=\eta_{\text {out }} \nabla^2 \mathbf{B}$. The two subdomains are coupled through Eq. \eqref{eq8}.

Within the inner subdomain, standard Dirichlet boundary conditions are imposed at the wall: the number density $n$ is fixed to its boundary value and the plasma velocity essentially satisfies the equivalent no-slip condition $\mathbf{V}=0$. The normal component of the magnetic field at the resistive wall is self-consistently updated by Eq. \eqref{eq8}, while the tangential components are determined through decoupled iteration of the magnetic field in the inner and outer subdomains. An ideal-wall condition, i.e., $\hat{n}\cdot\mathbf{B}=0$, is imposed at the outer boundary of the external vacuum region, which is the outer boundary of the entire computational domain.

For time advancement, the semi-implicit scheme of NIMROD~\cite{Sovinec2004} is employed, with the time step adaptively adjusted according to the convective CFL condition. The initial time step is approximately $\mathrm{10^{-8}s}$, and is appropriately reduced during the nonlinear phase to ensure accuracy and stability. In the spatial discretization, high-order spectral-element basis functions with Gauss–Lobatto–Legendre nodal distribution~\cite{Boyd2000} are used in the poloidal cross-section, with the spectral element order set to 4, so as to ensure adequate resolution of anisotropic thermal transport and boundary-layer structures.

\subsection{\label{sec:level23}Initial equilibrium}

\begin{figure}[htbp]
	\centering
	
	\begin{minipage}[c]{0.48\textwidth}
		\centering
		\subfloat[Pressure and safety factor profiles.]{
			\includegraphics[width=\linewidth]{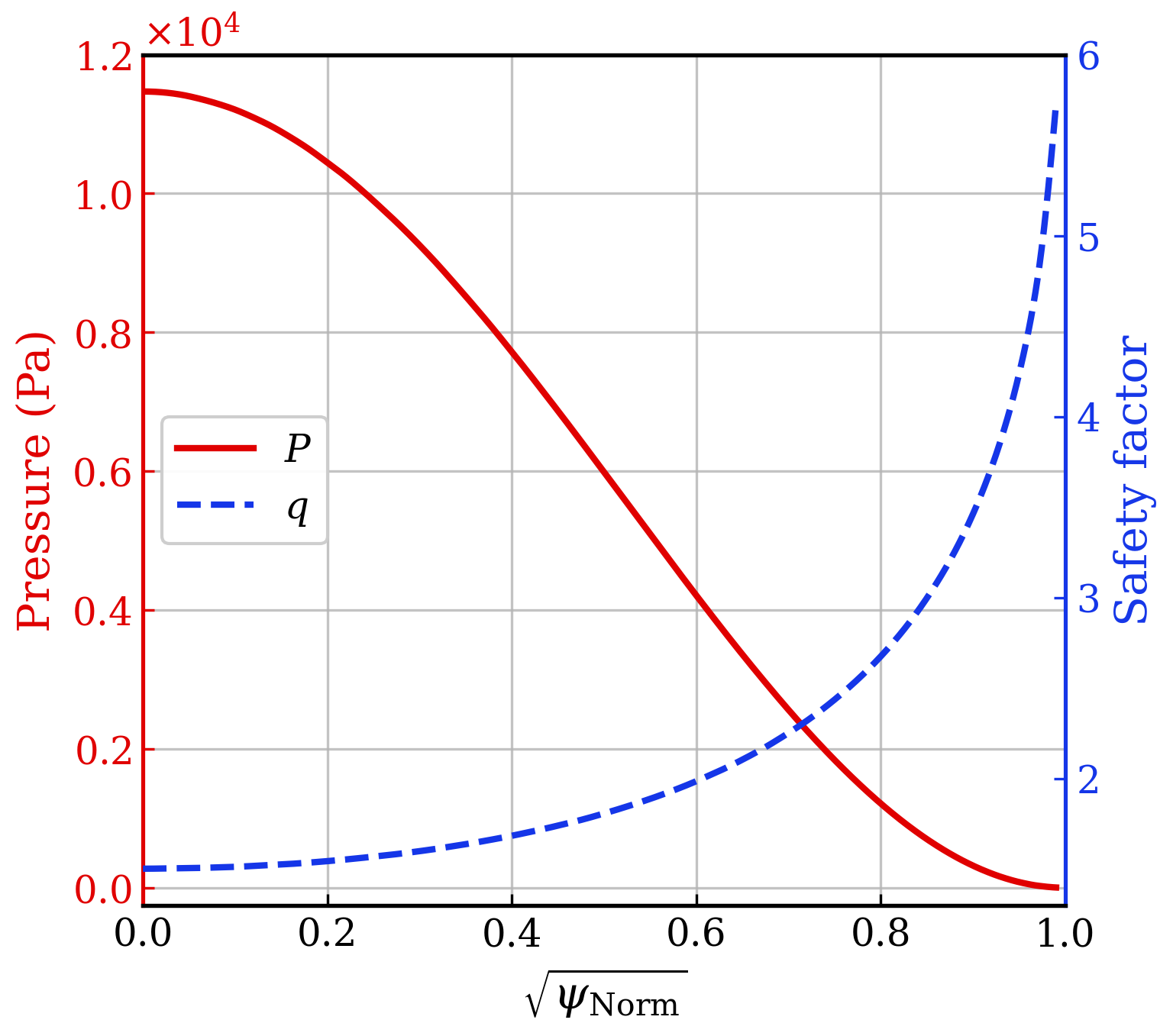}
			\label{pressure_and_safety_factor_profiles}
		}
		
		\vspace{0.3cm}
		
		\subfloat[Number density and temperature profiles.]{
			\includegraphics[width=\linewidth]{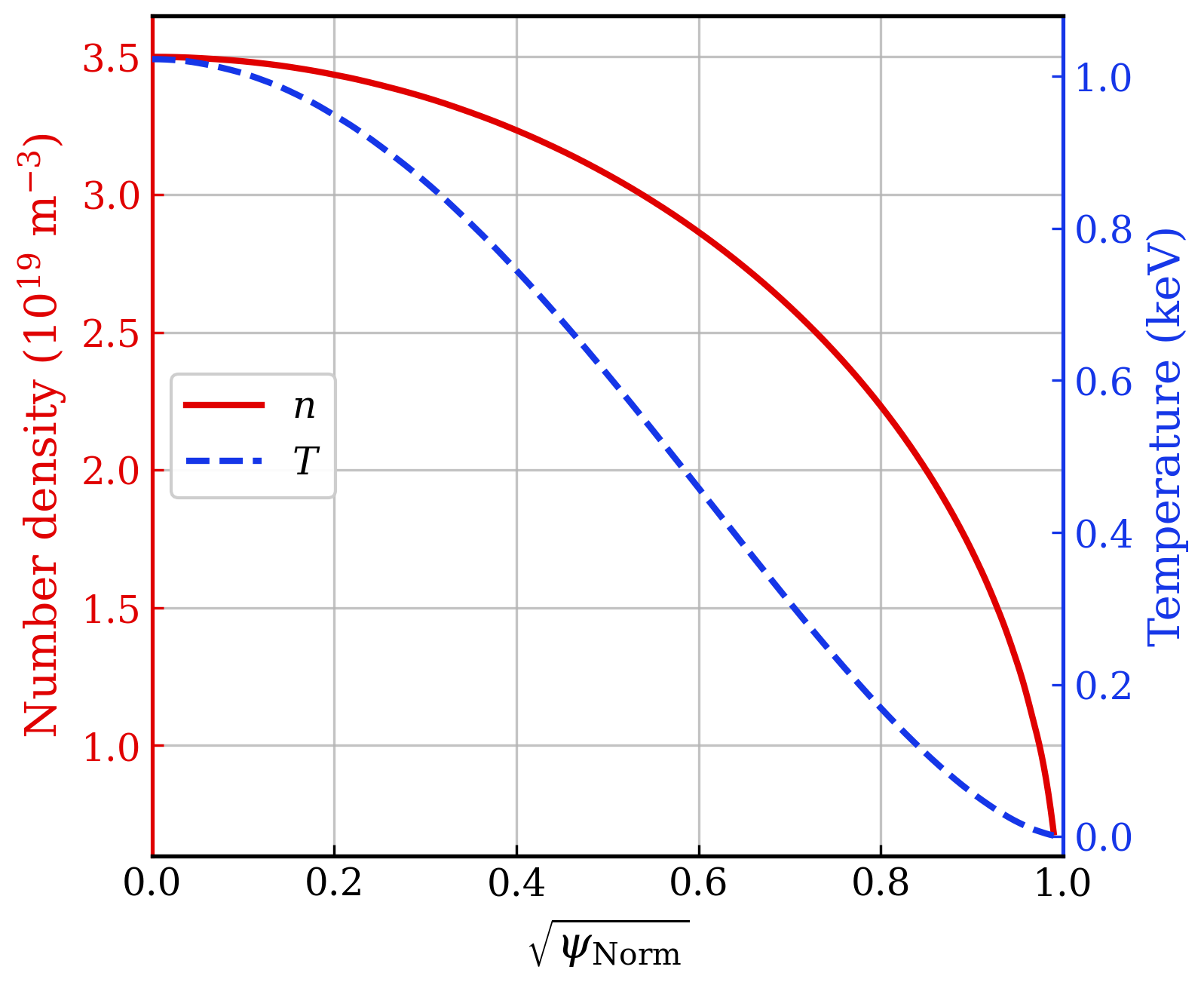}
			\label{number_density_and_temperature_profiles}
		}
	\end{minipage}%
	\hfill
	\begin{minipage}[c]{0.48\textwidth}
		\centering
		\subfloat[Contour plot of the poloidal magnetic flux.]{
			\includegraphics[width=\linewidth]{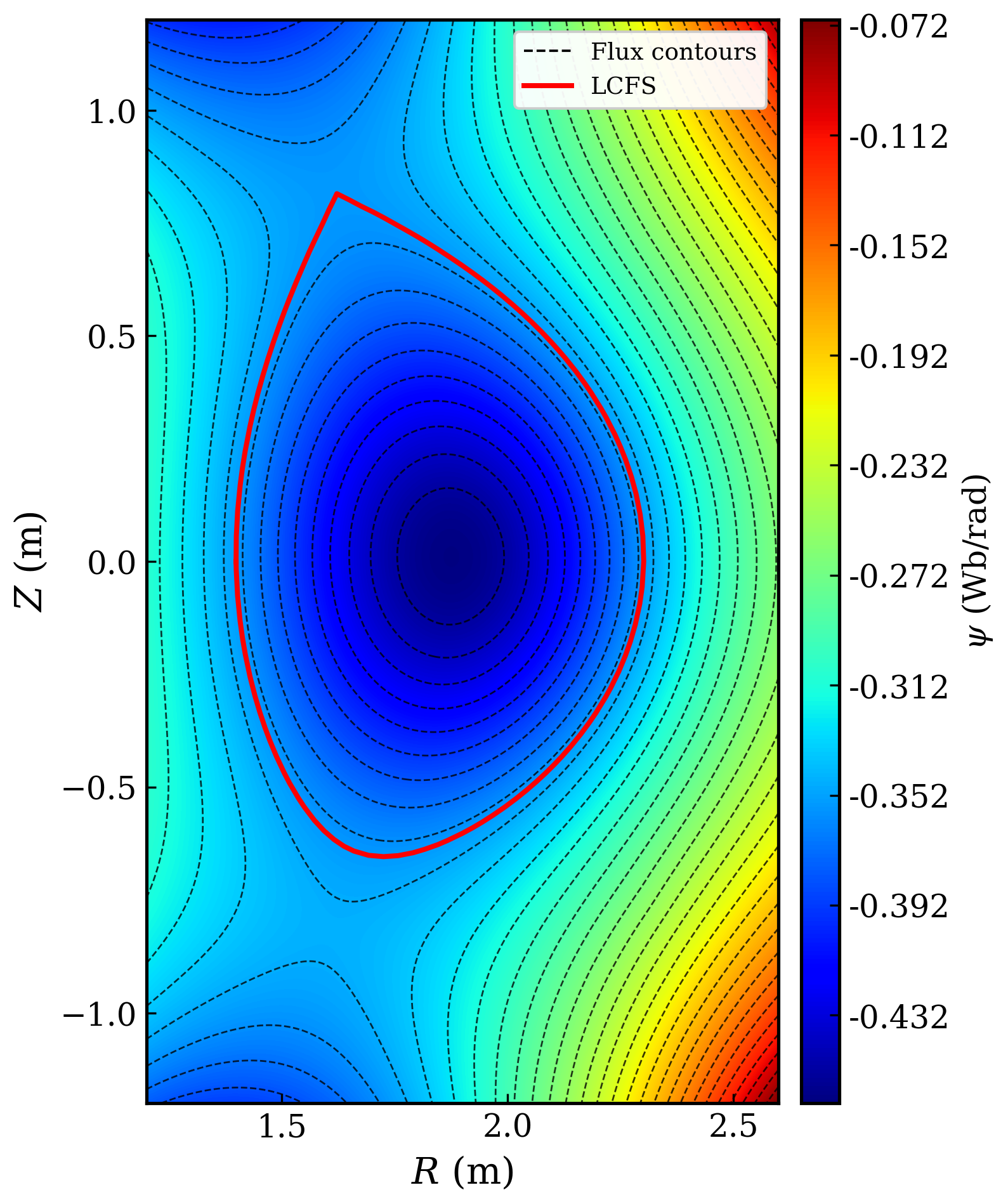}
			\label{contour_magnetic_field}
		}
	\end{minipage}
	
	\caption{Equilibrium profiles and magnetic configuration of EAST discharge \#71230 at 4800 ms. (a) Pressure and safety factor profiles; (b) number density and temperature profiles and (c) poloidal magnetic flux distribution and the last closed flux surface (red solid line).}
	\label{profiles_EAST}
\end{figure}

The initial equilibrium used in this study is reconstructed based on the experimental profiles of EAST discharge \#71230 at 4800 ms~\cite{Li2024}. Fig. \ref{profiles_EAST} presents the pressure profile, safety factor profile, particle number density profile, and temperature profile of this equilibrium, as well as the magnetic flux contour. The density profile is set to $n=n_0(P/P_0)^{1/5}$ according to the experimental diagnostic data~\cite{Li2024,Zafar2021}, where $P_0$ and $n_0$ are the pressure and number density at the magnetic axis, respectively. The main equilibrium parameters are listed in Tab. \ref{tab:equilibrium_params}. The reconstruction is carried out using the NIMEQ code~\cite{Howell2014, Li2021}, which solves the Grad–Shafranov equation via a spectral finite element method and is capable of self-consistently computing free-boundary equilibria in conjunction with the poloidal field coil configuration of EAST.

\begin{table}[htbp]
	\centering
	\caption{Key equilibrium parameters used in the simulations.}
	\label{tab:equilibrium_params}
	\begin{tabular}{c c c c}
		\toprule
		Description & Symbol & Value & Unit \\
		\midrule
		Minor radius & $a$ & 0.45 & m \\
		Major radius & $R_0$ & 1.85 & m \\
		Elongation & $\kappa$ & 1.52 & 1 \\
		Triangularity & $\delta$ & 0.37 & 1 \\
		Toroidal magnetic field at axis & $B_{\phi 0}$ & 1.79 & T \\
		Plasma current & $I_p$ & 0.37 & MA \\
		Density at magnetic axis & $n_0$ & $3.50\times10^{19}$ & m$^{-3}$ \\
		Temperature at magnetic axis & $T_0$ & $1.02\times10^3$ & eV \\
		Safety factor at magnetic axis & $q_0$ & 1.50 & 1 \\
		Normalized $\beta$ & $\beta_N$ & 0.44 & 1 \\
		Alfv\'en time & $\tau_A$ & $6.05\times10^{-7}$ & s \\
		Lundquist number & $S$ & $6.63\times10^5$ & 1 \\
		Prandtl number & $Pr$ & 68.41 & 1 \\
		Parallel thermal conductivity & $\chi_\parallel$ & $1.0\times10^5$ & m$^2$/s \\
		Perpendicular thermal conductivity & $\chi_\perp$ & 1.0 & m$^2$/s \\
		Resistive wall velocity & $\nu_w$ & $1.0\times10^{-4}$ & m/s \\
		\bottomrule
	\end{tabular}
\end{table}

\subsection{\label{sec:level24}Resistive wall model with three wall geometries}

\begin{figure}[htbp]
	\centering
	\includegraphics[width=0.5\linewidth]{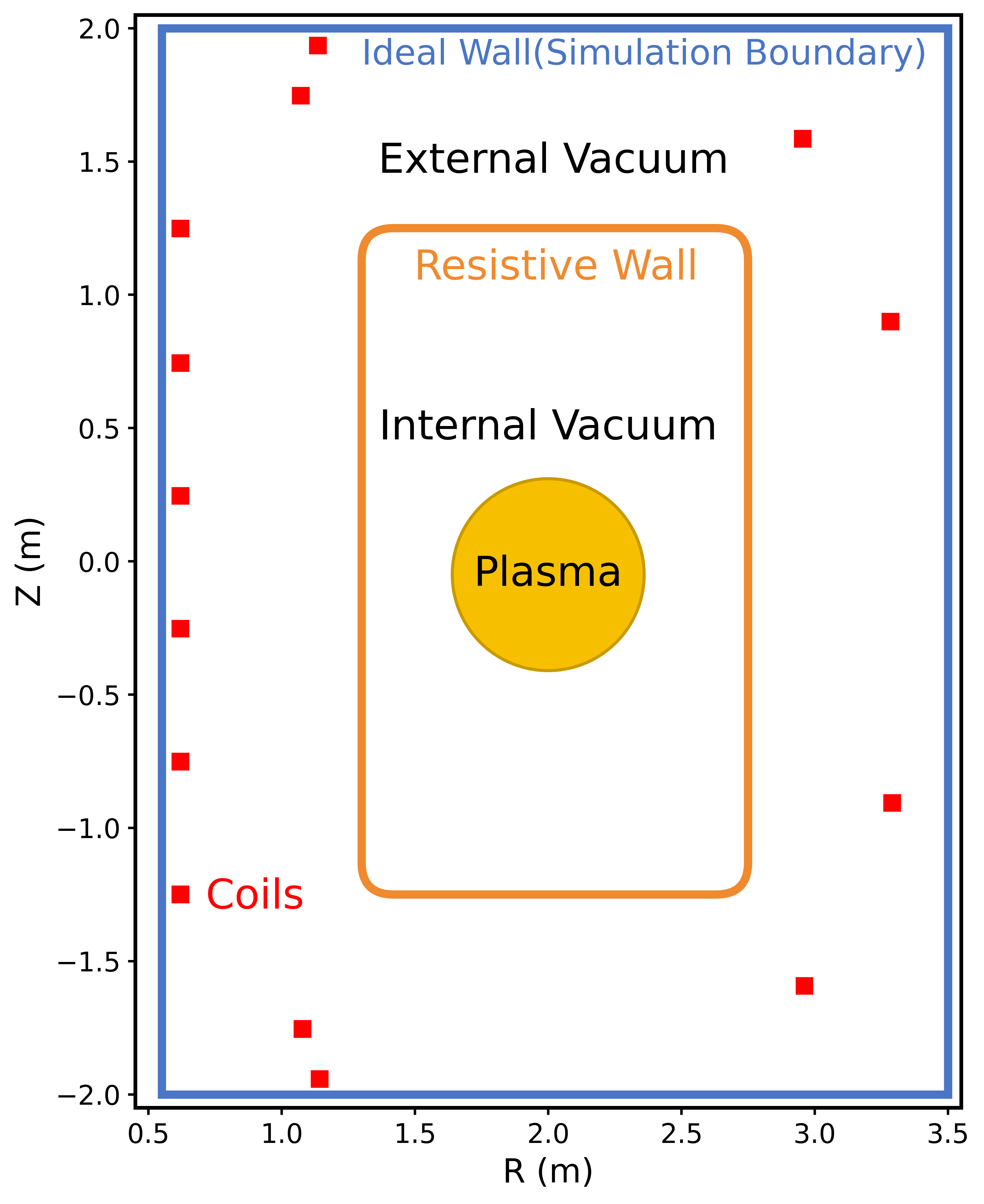}
	\caption{Schematic of the resistive-wall configuration adopted in the NIMROD simulations. The yellow region denotes the plasma, surrounded by the internal and external vacuum regions. The blue solid line represents the computational boundary, and the orange solid line represents the inner resistive wall. The 14 small red rectangles indicate the external coils included in the simulations. The wall contour and plasma shape are shown schematically to illustrate the arrangement of the computational domains.}
	\label{resistive_wall_model}
\end{figure}

\begin{figure}[htbp]
	\centering
	\newcommand{\wallfigwidth}{0.4\linewidth}
	
	\subfloat[Rounded-rectangular wall]{%
		\includegraphics[width=\wallfigwidth]{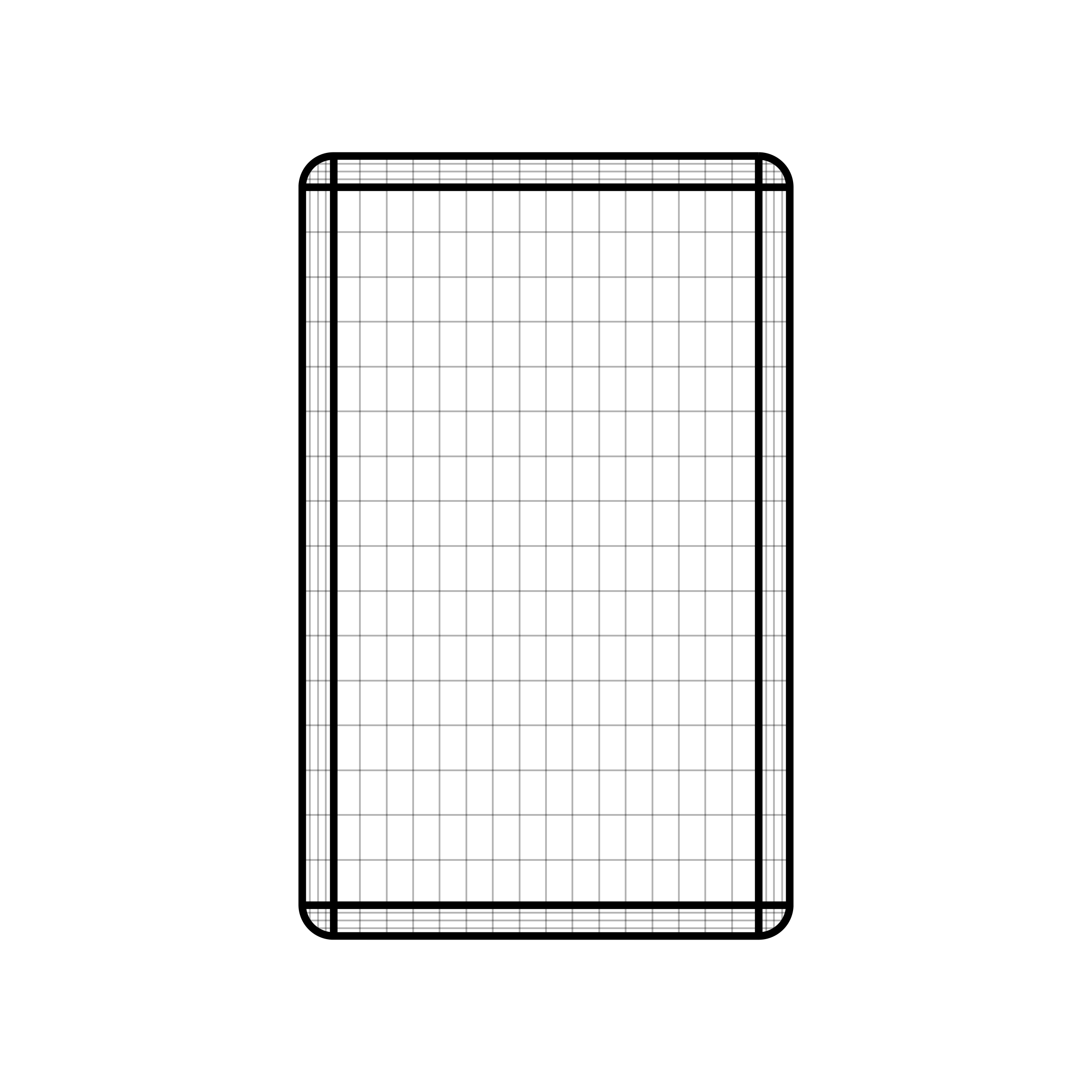}%
		\label{wall_shape_a}%
	}
	\par\medskip
	
	\subfloat[Semicircular wall]{%
		\includegraphics[width=\wallfigwidth]{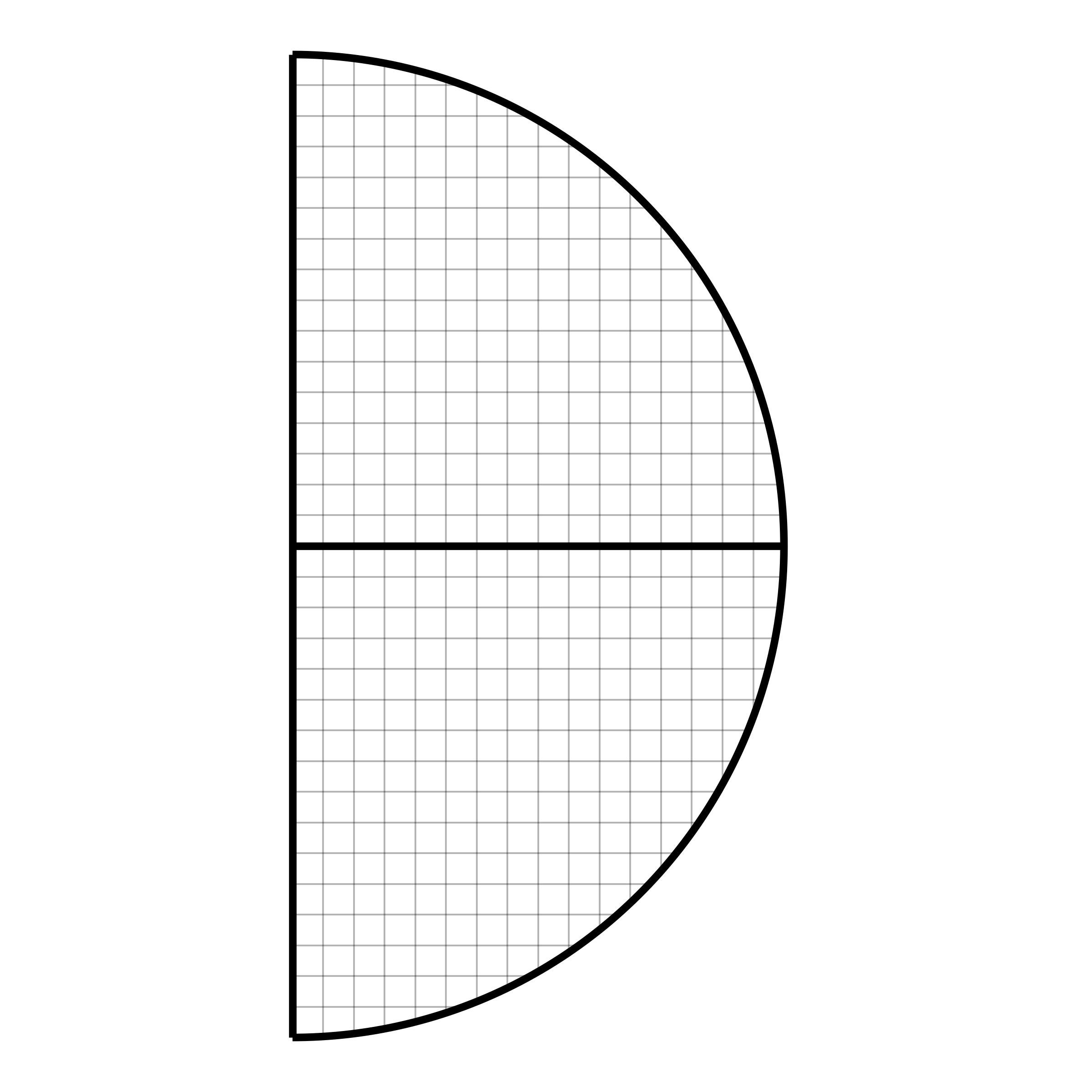}%
		\label{wall_shape_b}%
	}
	\par\medskip
	
	\subfloat[D-shaped wall]{%
		\includegraphics[width=\wallfigwidth]{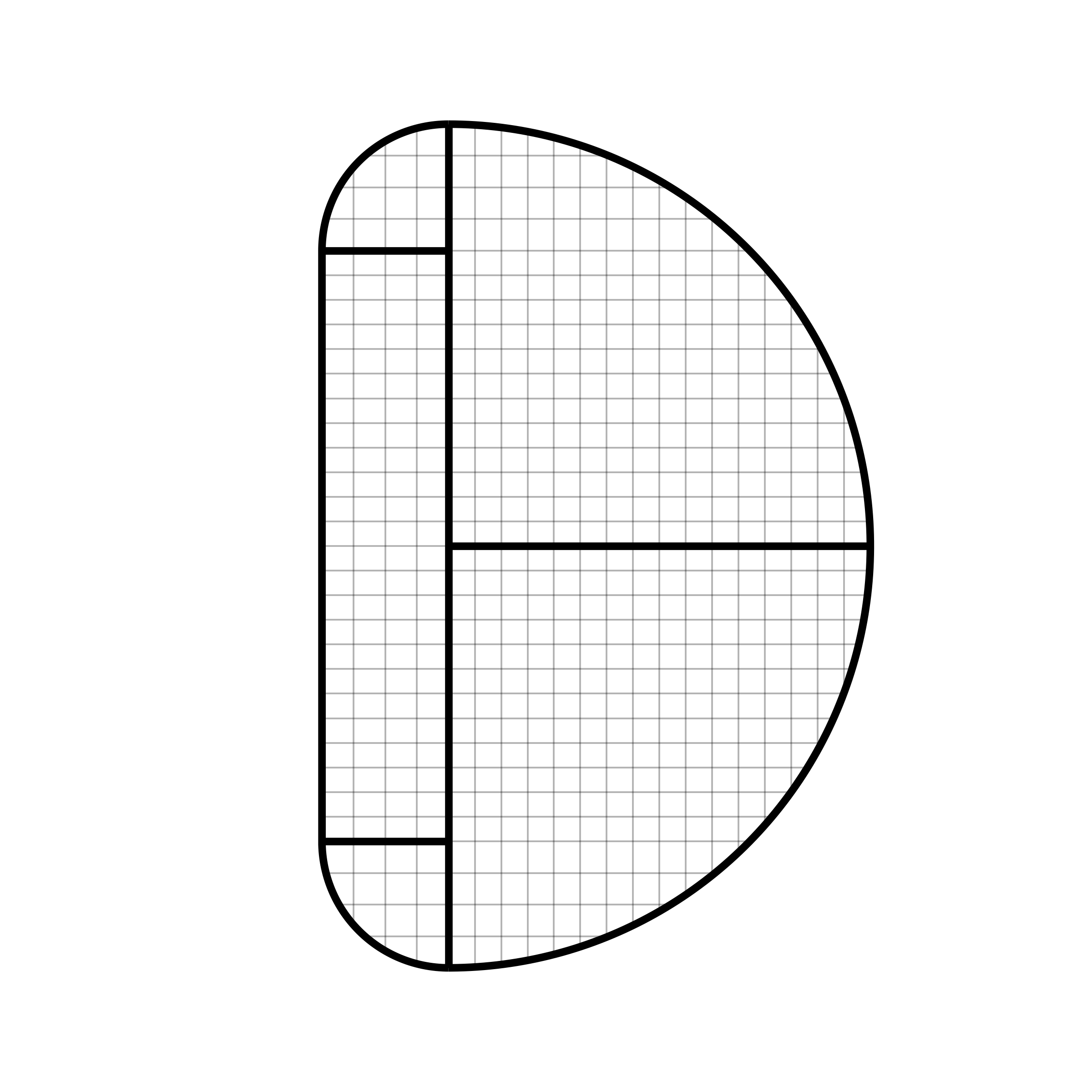}%
		\label{wall_shape_c}%
	}
	
	\caption{The (a) rounded-rectangular wall, (b) semicircular wall, and (c) D-shaped wall, geometries as well as the corresponding domain decompositions for finite element meshes used in simulations. The wall geometries and the corresponding computational meshes are shown schematically.}
	\label{wall_shape}
\end{figure}

Fig. \ref{resistive_wall_model} illustrates the resistive-wall model adopted in the NIMROD simulations. The resistive wall separates the internal and external vacuum regions and can be replaced by any of the three wall geometries shown in Fig. \ref{wall_shape}; the rounded-rectangular configuration shown in Fig. \ref{wall_shape_a} is used as an example in Fig. \ref{resistive_wall_model}, with the plasma confined within the internal vacuum region and the external poloidal-field coils located in the external vacuum region. The outer ideal wall remains rectangular for all resistive-wall configurations and, being sufficiently far from the resistive wall, its shape has a negligible influence on the simulation results; it also serves as the computational boundary.

Fig. \ref{wall_shape_a} shows the rounded-rectangular wall used in previous work~\cite{Li2024}, located at $R\in[1.3,  2.7]\mathrm{m}$ and $Z\in[-1.4, 1.4]\mathrm{m}$. This shape serves as the baseline case for direct comparison with previous results. Fig. \ref{wall_shape_b} shows the semicircular wall, which consists of upper and lower quarter-circular arcs, featuring a relatively simple configuration. To keep the area approximately unchanged, this wall provides greater sizes in both the vertical and horizontal directions compared to the rectangular wall. 
Fig. \ref{wall_shape_c} shows the D-shaped wall, which consists of two large quarter-circular arcs on the outboard side and two smaller quarter-circular arcs connected by a straight segment on the inboard side. The corresponding computational domain is divided into five subdomains, including four quarter-circular regions and one rectangular region. This simplified geometry more closely follows the cross-sectional contour of the EAST vacuum vessel than the other two wall configurations. 

The internal areas of the three walls are kept approximately the same, with deviations of less than 5\%, so as to eliminate interference from area differences. The initial separatrix is located inside the wall in all cases, with the nearest distance to the wall being approximately 0.1 m, which reserves sufficient space for the free drift of the plasma during the initial stage of the VDE. 

For each wall model, both axisymmetric and non-axisymmetric simulations are performed. The axisymmetric simulations retain only the $n_\phi=0$ component in the toroidal direction, neglecting all non-axisymmetric perturbations. Such simulations correspond to the axisymmetric model underlying most existing VDE feedback control systems and serve as a reference baseline for quantitatively evaluating the non-axisymmetric effects. The non-axisymmetric simulations retain Fourier components from $n_\phi=0$ to $n_\phi=10$ in the toroidal direction. Previous studies~\cite{Li2024} have shown that high-$n_\phi$ modes grow first during the early linear stage of the VDE, driving the formation of edge magnetic island chains; subsequently, low-$n_\phi$ modes become dominant in the nonlinear stage, eventually accelerating the thermal quench and current quench. The truncation retaining $n_\phi\le10$ has been proven sufficient for a convergent description of the above processes~\cite{Li2024}.

Except for the different toroidal Fourier truncations, all other physical parameters and mesh settings are kept identical between the axisymmetric and non-axisymmetric simulations.
Six simulations are performed, comprising one axisymmetric and one three-dimensional calculation for each wall geometry. 
All three wall configurations are discretized using composite meshes, with the corresponding submesh layouts shown in Fig. \ref{wall_shape}. Identical mesh nodes are imposed along the shared boundaries between adjacent submeshes to ensure conforming connections. For all three configurations, the large quarter-circular submeshes use mx=my=48, whereas the small quarter-circular submeshes use mx=my=12; the central rectangular submesh of the rounded-rectangular configuration also uses mx=my=48. Here, mx and my denote the numbers of cells along the two logical mesh directions, and a polynomial degree of $\texttt{poly\_degree}=4$ is adopted for all submeshes.
These simulations track the vertical displacement, thermal-energy loss, and plasma-current decay over case-dependent time intervals. 


\section{\label{sec:level3}Results and Analysis}

\subsection{\label{sec:level31}Effects of Wall Shape and Dimensionality on the Global Evolution of VDE}

\begin{figure}[htbp]
	\centering
	\subfloat[The total internal energy $E_{th}$ evolutions with time.]{
		\includegraphics[width=1.0\linewidth]{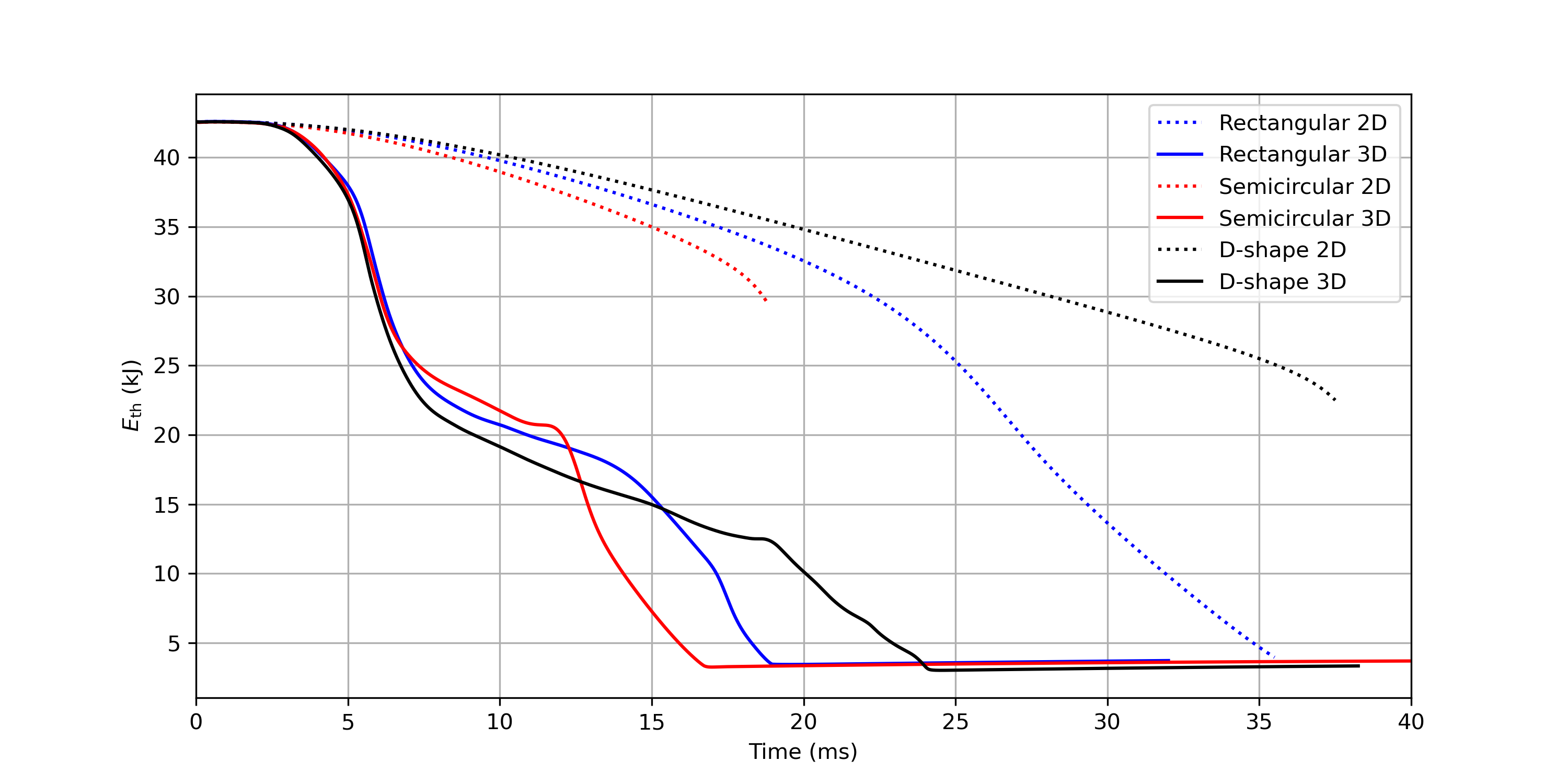}
		\label{E_vs_time}
	}
	\hfill
	\subfloat[The total plasma current $I_p$ evolutions with time.]{
		\includegraphics[width=1.0\linewidth]{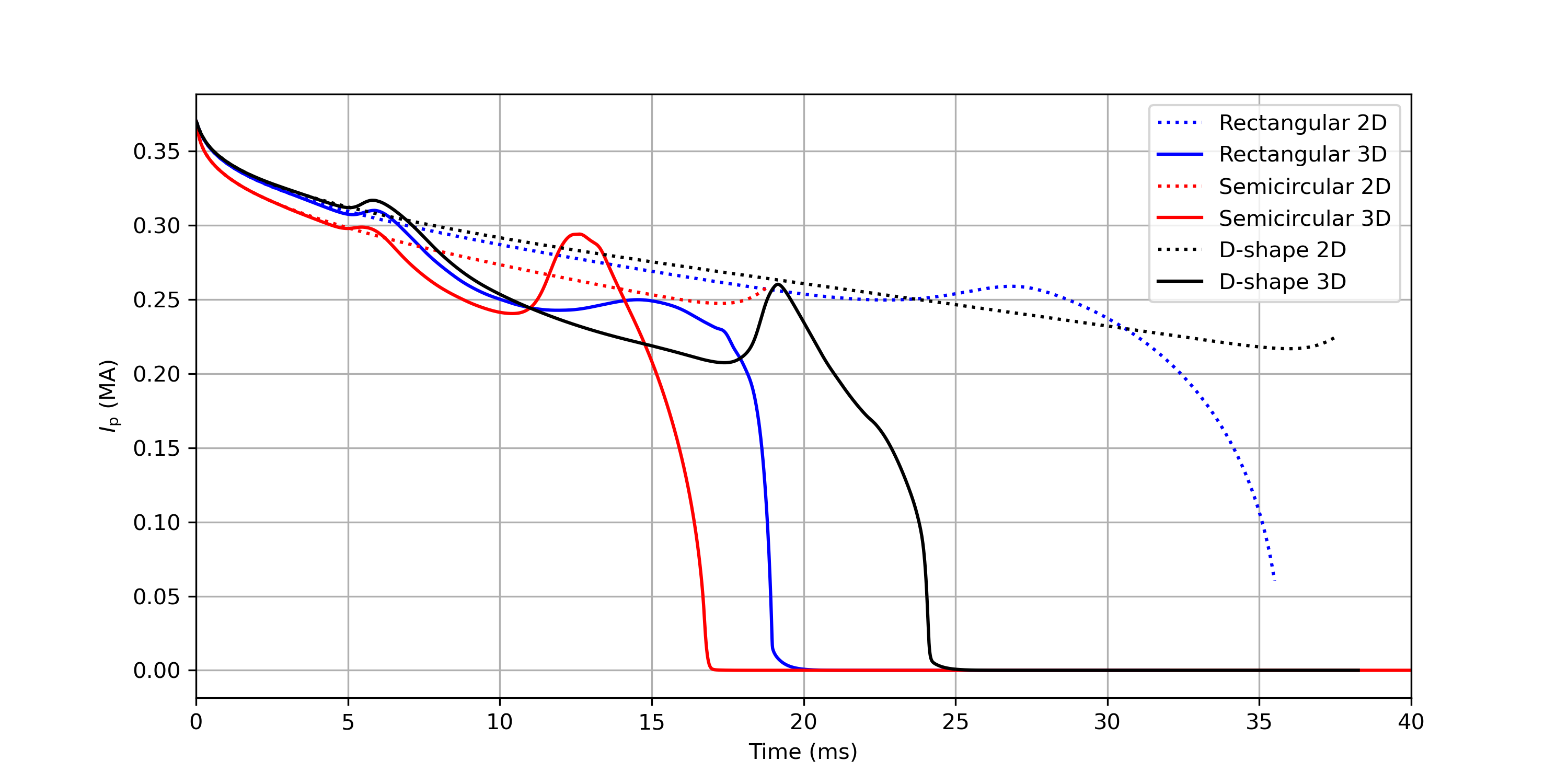}
		\label{I_vs_time}
	}
	\caption{The temporal evolutions of (a) the total internal energy $E_{th}$ and (b) the plasma current $I_p$ from two-dimensional (dashed lines) and three-dimensional (solid lines) simulations for the three wall shapes.}
	\label{E_and_I_vs_time}
\end{figure}

Fig. \ref{E_and_I_vs_time} presents the temporal evolution of the total internal energy $E_{\rm th}$ and plasma current $I_{\rm p}$ in the two-dimensional (dashed lines) and three-dimensional (solid lines) simulations for the three wall geometries. All cases start from an internal energy of approximately 42.5 kJ and a plasma current of approximately 0.37 MA.

As shown in Fig. \ref{E_vs_time}, the axisymmetric cases generally exhibit a more gradual decrease in internal energy than the three-dimensional cases. In all three-dimensional cases, the internal energy decreases gradually from its initial value of approximately 42.5 kJ during the first 5 ms. A rapid decrease follows between 5 and 8 ms, reducing the internal energy to approximately 22-25 kJ. The three wall geometries show similar behavior during this stage. A subsequent rapid decrease occurs at different times for the three configurations, with the internal energy approaching a residual level of approximately 3-4 kJ at around 17 ms for the semicircular wall, 19 ms for the rounded-rectangular wall, and 24 ms for the D-shaped wall.

\begin{figure}[p]
	\centering
	\includegraphics[width=0.9\linewidth]{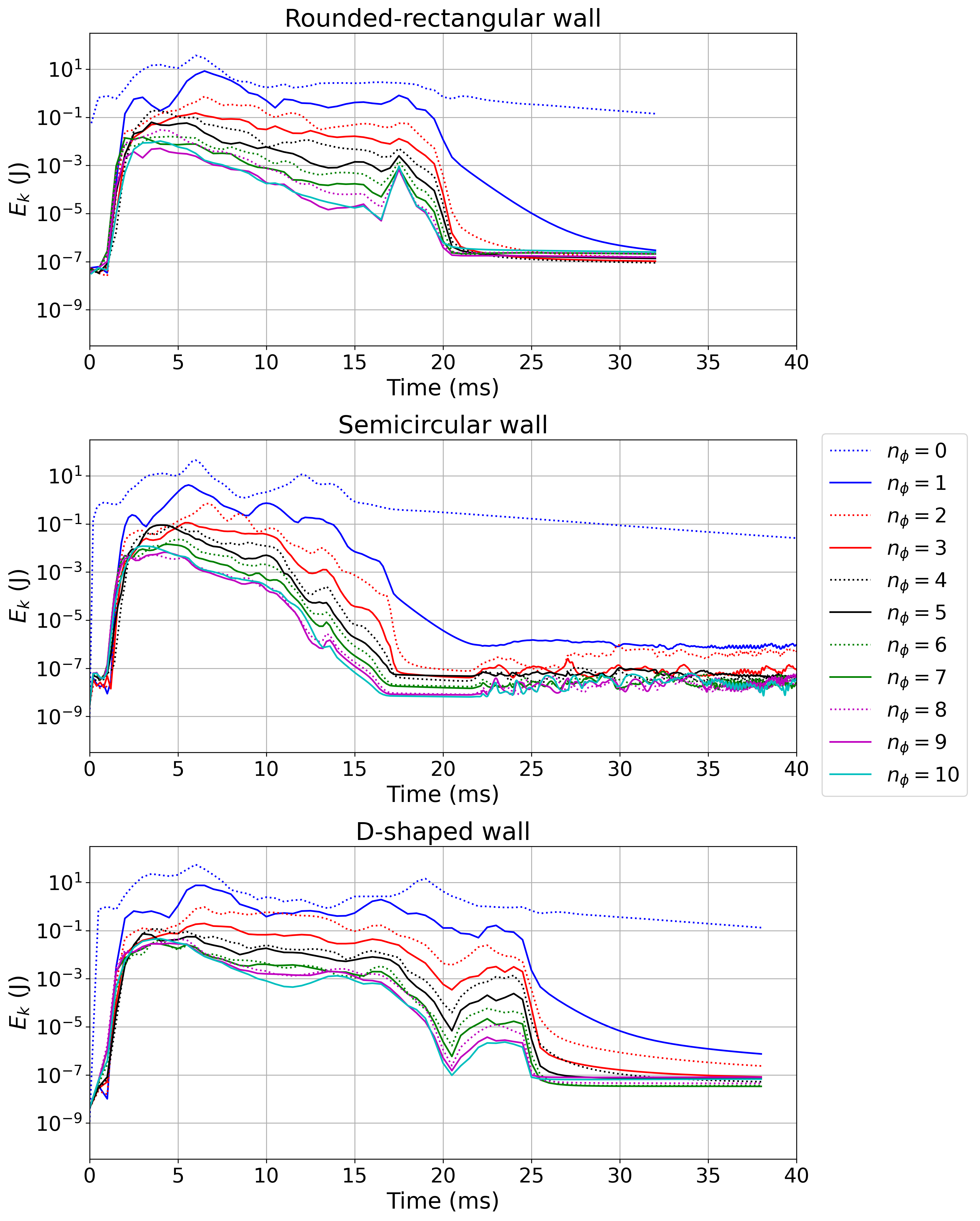}
	\caption{Kinetic energy $E_k$ evolution of toroidal modes $n_\phi = 0-10$ for the three wall geometries.}
	\label{Ek_modes_by_geometry}
\end{figure}

\begin{figure}[p]
	\centering
	\includegraphics[width=0.9\linewidth]{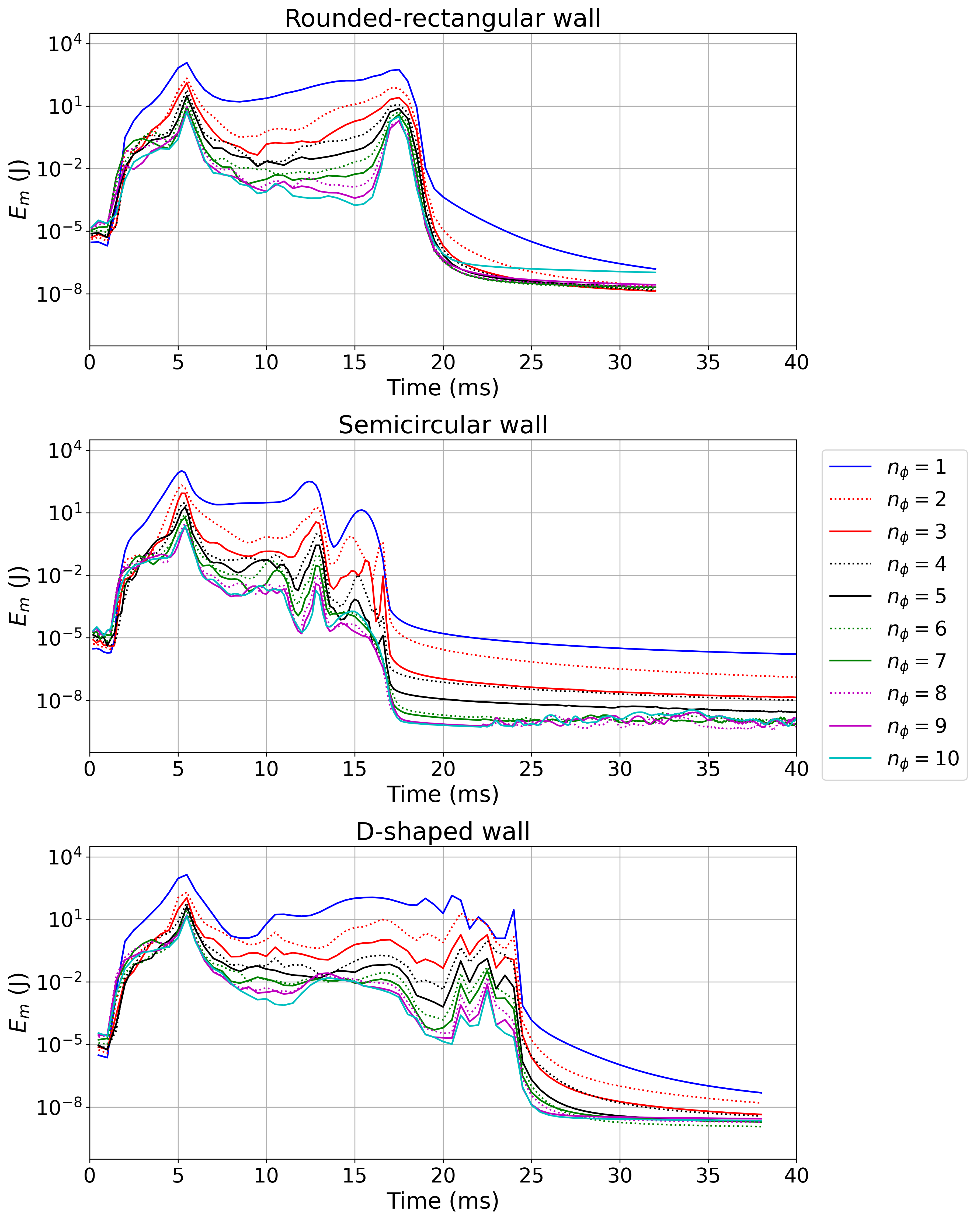}
	\caption{Magnetic energy $E_m$ evolution of toroidal modes $n_\phi = 1-10$ for the three wall geometries.}
	\label{Em_modes_by_geometry}
\end{figure}

As shown in Fig. \ref{I_vs_time}, the plasma current initially decreases gradually in all cases. Transient increases in the plasma current are observed before the final rapid current decay, particularly for the semicircular and D-shaped walls in the three-dimensional simulations. The plasma current decreases to nearly zero at approximately 17, 19, and 24 ms for the semicircular, rounded-rectangular, and D-shaped walls, respectively. In the axisymmetric simulations, the rounded-rectangular case undergoes a pronounced current decrease at a later time, whereas the semicircular and D-shaped cases retain substantial plasma current at the ends of their respective simulation intervals.
Figs. \ref{Ek_modes_by_geometry} and \ref{Em_modes_by_geometry} show the temporal evolution of the kinetic and magnetic energies of individual toroidal Fourier modes, respectively. Fig. 5 includes toroidal modes $n_\phi=0-10$, while Fig. 6 shows the non-axisymmetric modes $n_\phi=1-10$. Among the non-axisymmetric modes, the $n_\phi=1$ mode generally attains the largest kinetic and magnetic energies and persists into the late decay phase. Higher-$n_\phi$ modes generally exhibit lower energy levels and faster decay.

In all three wall configurations, the non-axisymmetric magnetic energies exhibit a pronounced peak at approximately 5–6 ms, coinciding with the initial rapid decrease in the total internal energy shown in Fig. \ref{E_vs_time}. The subsequent modal evolution shows a stronger dependence on wall geometry. The rounded-rectangular case exhibits a relatively synchronized secondary enhancement of several modes near 17–18 ms, whereas the semicircular case displays several successive peaks between approximately 12 and 17 ms. For the D-shaped wall, appreciable fluctuations in the non-axisymmetric mode energies persist until approximately 24 ms.

The final rapid decrease in non-axisymmetric mode energies occurs at approximately 17–18 ms for the semicircular wall, 19–20 ms for the rounded-rectangular wall, and 24–25 ms for the D-shaped wall. Low-$n_\phi$ energy tails persist beyond these intervals. The same temporal ordering is observed in the final rapid decrease in plasma current in Fig. \ref{I_vs_time}.

\begin{figure}[p]
	\centering
	\subfloat[
	The major radial coordinate $R$ of the magnetic axis
	evolutions with time.
	]{
		\includegraphics[width=1.0\linewidth]{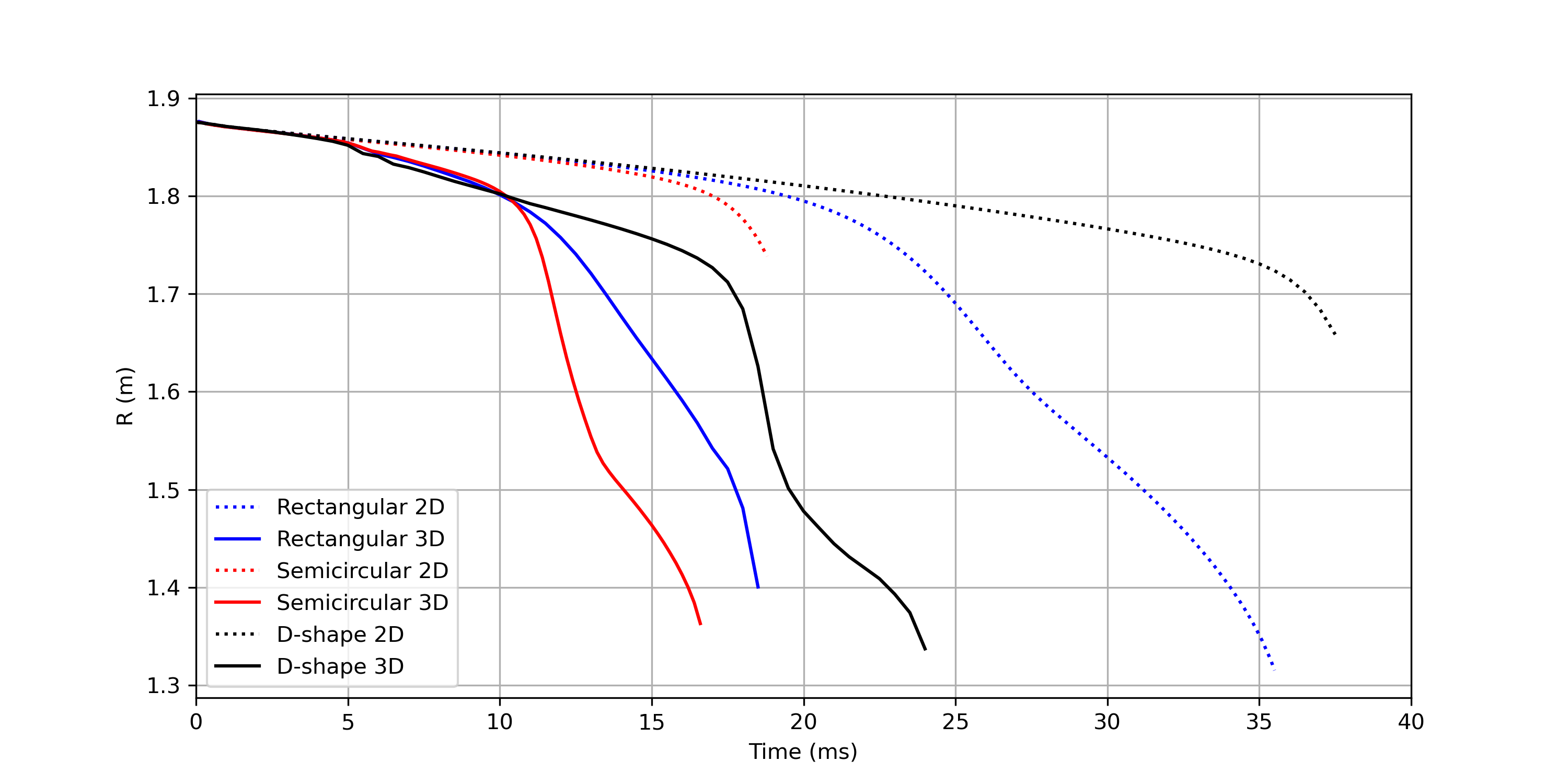}
		\label{R_vs_time}
	}
	
	\par\medskip
	
	\subfloat[
	The vertical coordinate $Z$ of the magnetic axis
	evolutions with time.
	]{
		\includegraphics[width=1.0\linewidth]{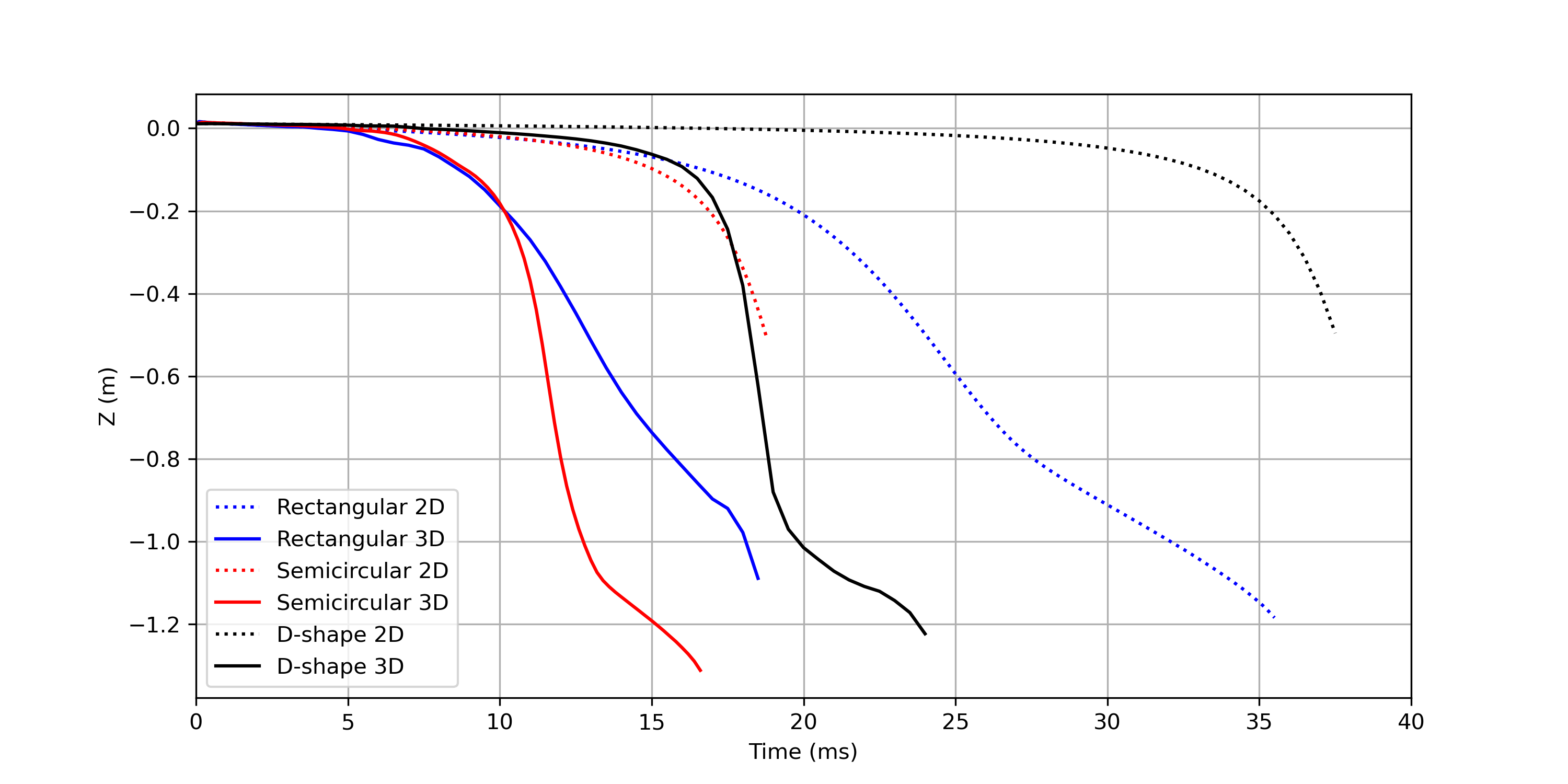}
		\label{Z_vs_time}
	}
	
	\caption{
		The temporal evolutions of the (a) major radial coordinate $R$
		and (b) the vertical coordinate $Z$ of the magnetic axis, for the three wall geometries.
	}
	\label{R_Z_vs_time}
\end{figure}

Fig. \ref{R_Z_vs_time} shows the temporal evolutions of the major radial coordinate R and the vertical coordinate Z of the magnetic axis in the two-dimensional and three-dimensional simulations for the three wall shapes.
As shown in Fig. \ref{R_vs_time}, the magnetic axis moves radially inward throughout the displayed evolution in all six cases. During the initial stage, the radial trajectories remain close to one another, with the magnetic axis moving gradually inward from an initial position of approximately 1.875 m. As the VDE develops, the inward displacement becomes more pronounced, and differences among the wall geometries and simulation dimensionalities gradually emerge.

The inward motion of the magnetic axis generally develops earlier in the three-dimensional simulations than in the corresponding axisymmetric cases. For the D-shaped wall, the radial coordinate decreases from approximately 1.875 m to 1.34 m in the three-dimensional simulation and to 1.66 m in the axisymmetric simulation over the respective displayed intervals, corresponding to inward displacements of approximately 0.54 and 0.22 m. The earlier development of the inward motion in the three-dimensional cases coincides with the enhanced thermal-energy loss observed in Fig. \ref{E_vs_time}.

Among the three-dimensional cases, the D-shaped wall exhibits the largest radial displacement over the displayed interval, followed by the semicircular and rounded-rectangular walls. The corresponding inward displacements are approximately 0.54, 0.52, and 0.48 m, respectively. The semicircular case exhibits an earlier acceleration of the inward motion, whereas the D-shaped case undergoes a pronounced radial contraction at approximately 18–20 ms. In the axisymmetric simulations, the rounded-rectangular case reaches the smallest radial coordinate among the three geometries. The different durations of the simulated trajectories should be taken into account when comparing the final displacement amplitudes.

As shown in Fig. \ref{Z_vs_time}, the magnetic axis moves downward in all six cases. During the initial stage, the vertical trajectories exhibit relatively small differences among the three wall geometries. In the three-dimensional simulations, the semicircular case undergoes a pronounced acceleration of the downward motion at approximately 10–13 ms, followed by the rounded-rectangular case. The D-shaped case exhibits a relatively slow initial descent and a rapid downward displacement at approximately 17–20 ms.

The vertical displacement develops substantially earlier in the three-dimensional simulations than in the corresponding axisymmetric cases. For the three-dimensional semicircular, rounded-rectangular, and D-shaped configurations, the magnetic axis reaches vertical positions of approximately -1.31, -1.09, and -1.22 m, respectively, at the ends of the displayed trajectories. In the axisymmetric D-shaped case, the magnetic axis remains close to its initial vertical position for a considerably longer period, with a pronounced downward acceleration occurring after approximately 35 ms. These results are consistent with the earlier thermal-energy loss and plasma-current decay observed in the three-dimensional simulations.

\subsection{\label{sec:level32}Effects of Wall Shape and Dimensionality on Halo Current Evolution}

\begin{figure}[htbp]
	\centering
	\subfloat[
	The temporal evolution of the total halo current $I_{\mathrm{h}}$ and plasma current $I_p$ in the two-dimensional simulations for the three wall shapes.
	]{
		\includegraphics[width=0.9\linewidth]{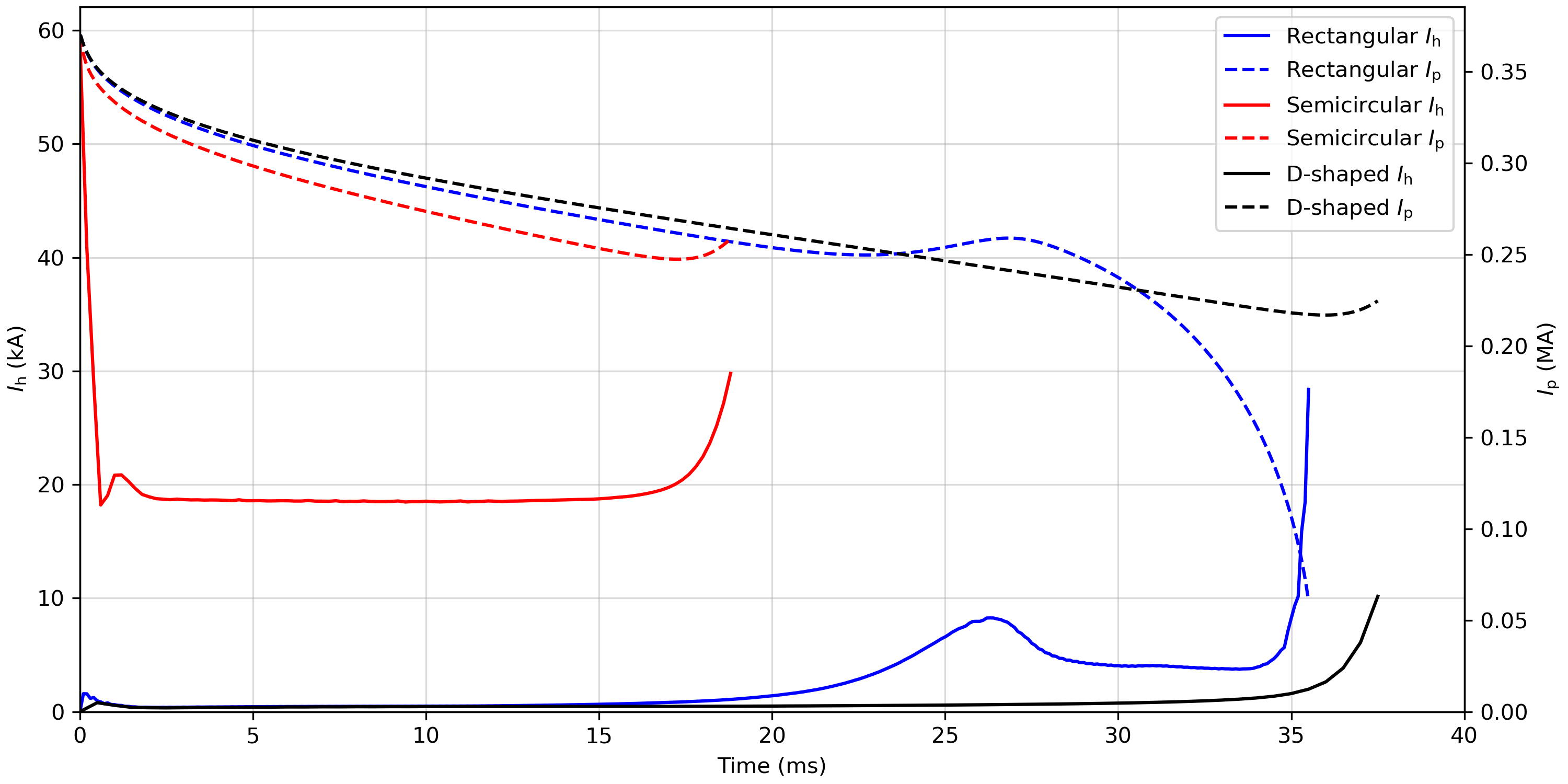}
		\label{halocur_wall_inflow_2D}
	}
	
	\par\medskip
	
	\subfloat[
	The temporal evolution of the total halo current $I_{\mathrm{h}}$ and plasma current $I_p$ in the three-dimensional simulations for the three wall shapes.
	]{
		\includegraphics[width=0.9\linewidth]{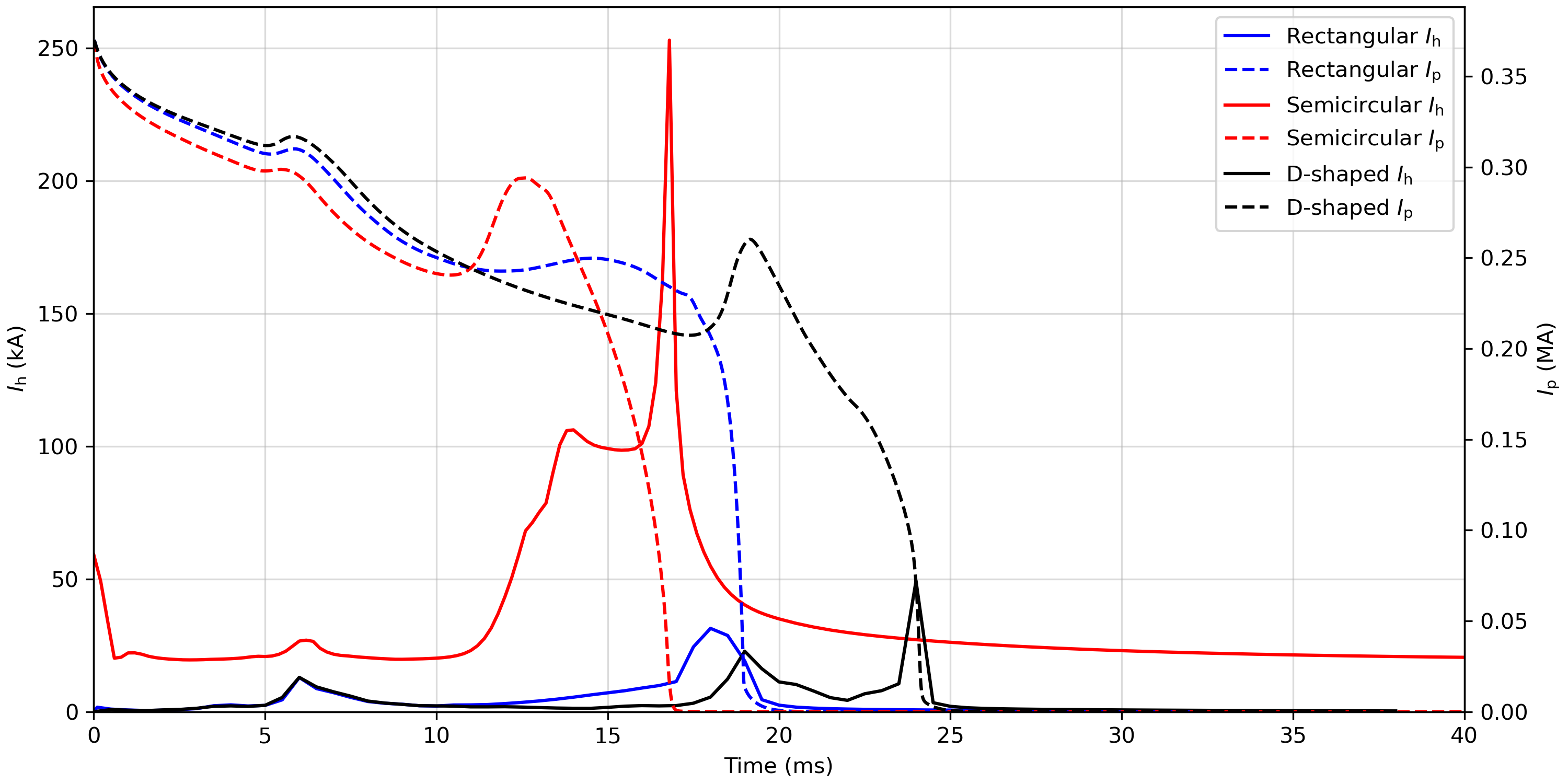}
		\label{halocur_wall_inflow_3D}
	}
	\caption{The temporal evolution of the total halo current $I_{\mathrm{h}}$ (solid lines) and plasma current $I_p$ (dashed lines) in the (a) two-dimensional and (b) three-dimensional simulations for the three wall shapes.}
	\label{halo_current_vs_time}
\end{figure}

Halo currents serve as the primary carrier of plasma–wall interactions during the VDE process, and their amplitude and toroidal distribution directly influence the wall loads. The halo current density $J_{\mathrm{h}}$ and halo current $I_{\mathrm{h}}$ are defined as
\begin{align}
	J_{\mathrm{h}} & =\vec{J}_{\mathrm{p}} \cdot \vec{n}, \label{eq9}\\
	I_{\mathrm{h}}(\phi) & =\oint R\left|J_{\mathrm{h}}\right| \mathrm{d} l,  \label{eq10}
\end{align}
where $J_{\mathrm{p}}$ denotes the poloidal component of current density, $\vec{n}$ denotes the unit vector normal to the magnetic surface $\vec{n}={\vec{B}}_p\times{\vec{J}}_t/\left|{\vec{B}}_p\times{\vec{J}}_t\right|$, $\vec{J}_t$ the current density component tangential to wall surface, $R$ the major radius, $l$ the poloidal arc length along the magnetic flux surface, the integral in Eq. \eqref{eq10} performs around the whole poloidal cross-section at any given toroidal angle $\phi$.
During a VDE, the evolution of the magnetic configuration and plasma–wall current paths can lead to substantial changes in the halo current. Fig. \ref{halo_current_vs_time} compares the temporal evolution of the halo current $I_{\rm h}$ and plasma current $I_{\rm p}$ for the three wall geometries in the two-dimensional and three-dimensional simulations. In both panels, the solid lines represent the halo current in kA, while the dashed lines represent the plasma current in MA.

In the axisymmetric simulations shown in Fig. \ref{halocur_wall_inflow_2D}, the halo-current evolution exhibits considerable differences among the three wall geometries. For the rounded-rectangular wall, the halo current remains relatively small during the initial stage, increases to a local maximum of approximately 8 kA at 26–27 ms, and subsequently decreases before rising rapidly to approximately 28 kA near the end of the simulation. For the D-shaped wall, the halo current remains small over most of the displayed interval and increases to approximately 10 kA during the final stage.

The semicircular wall exhibits a different evolution. The calculated halo-current signal initially reaches approximately 59 kA and rapidly decreases to approximately 18–20 kA, remaining close to this level until a subsequent increase to approximately 30 kA near the end of the displayed interval. A finite initial halo-current signal of approximately 59 kA is present in both the axisymmetric and three-dimensional semicircular cases. In the three-dimensional case, a residual signal of approximately 20 kA persists after the plasma current has decayed to nearly zero. Despite the similar initial halo currents, the three-dimensional case develops a much larger peak during the final current decay, indicating a substantial enhancement of the halo current by non-axisymmetric perturbations.

In the three-dimensional simulations shown in Fig. \ref{halocur_wall_inflow_3D}, the halo-current evolution exhibits several distinct peaks. An early local maximum occurs at approximately 6 ms for all three wall geometries, with amplitudes of approximately 13 kA for the rounded-rectangular and D-shaped walls and 27 kA for the semicircular wall. This early enhancement coincides with the pronounced growth of non-axisymmetric magnetic energies in Fig. \ref{Em_modes_by_geometry} and the initial rapid loss of internal energy in Fig. \ref{E_vs_time}, suggesting a possible association between the development of non-axisymmetric perturbations and enhanced cross-field current transport.

More substantial differences among the three wall geometries emerge during the subsequent evolution. For the semicircular wall, the halo current increases rapidly after approximately 11 ms, reaches a local maximum of approximately 105 kA near 14 ms, and develops a sharp principal peak of approximately 253 kA at 16.8 ms. For the rounded-rectangular wall, the halo current increases more gradually and reaches a principal peak of approximately 31 kA at 18 ms. The D-shaped wall exhibits an intermediate peak of approximately 22 kA near 19 ms, followed by a larger peak of approximately 50 kA at 24 ms.

The principal halo-current peaks occur during the final rapid decay of the plasma current, with the semicircular wall exhibiting the earliest and largest peak, followed in time by the rounded-rectangular and D-shaped walls. The peak halo-current amplitude decreases from the semicircular wall to the D-shaped wall and then to the rounded-rectangular wall. These results show that wall geometry affects both the timing and magnitude of the halo-current response during the nonlinear phase of the VDE.


\subsection{\label{sec:level33}Effects of Wall Geometry on Electromagnetic Forces in Three-Dimensional VDEs}

Wall forces pose a direct threat to the structural integrity of the device during VDEs. The thin-wall approximation applied in this simulation necessitates  the use of stresses because the current density per unit cross-section is infinitely large. Therefore, the net force on the resistive wall is calculated in the NIMROD code with the expression given by~\cite{Sovinec2019}
\begin{align}
	\vec{F} & =\int_{\text {wall }} \vec{J} \times \vec{B} \mathrm{~d} V \\
	&=\frac{1}{\mu_0}\left[\int_{S_{\text {in }}} \mathrm{d} \vec{S} \cdot\left(\vec{B} \vec{B}-\underline{I} \frac{B^2}{2}\right)+\int_{S_{\text {out }}} \mathrm{d} \vec{S} \cdot\left(\vec{B} \vec{B}-\underline{I} \frac{B^2}{2}\right)\right].
\end{align}
The wall force $\vec{F}$ is integrated over the inner and outer surfaces of the resistive wall.

\begin{figure}[htbp]
	\centering
	\subfloat[The temporal evolution of $F_\mathrm{x}$.]{
		\includegraphics[width=0.55\linewidth]{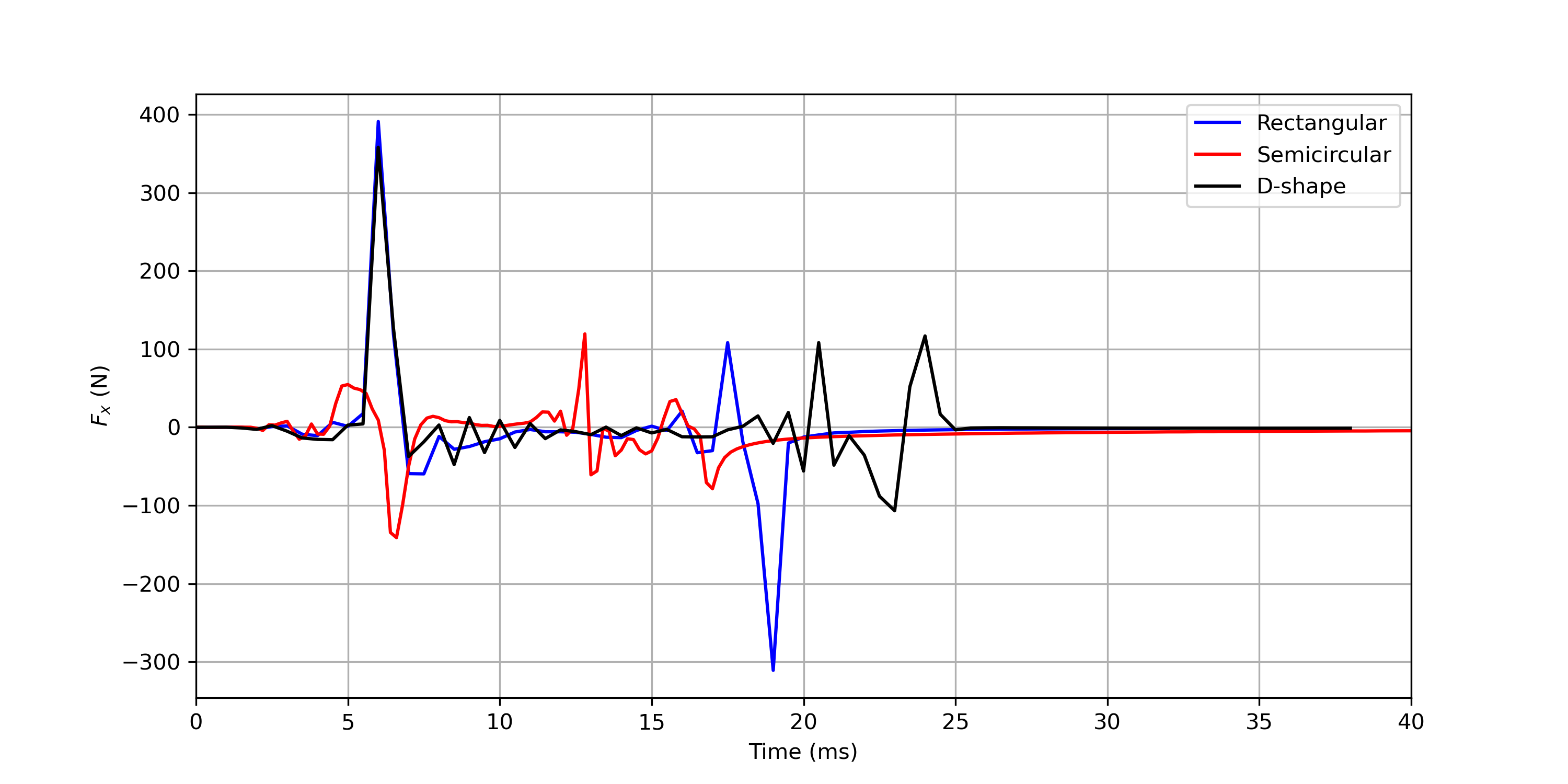}
		\label{Fx_vs_time}
	}
	\hfill
	\subfloat[The temporal evolution of $F_\mathrm{y}$.]{
		\includegraphics[width=0.55\linewidth]{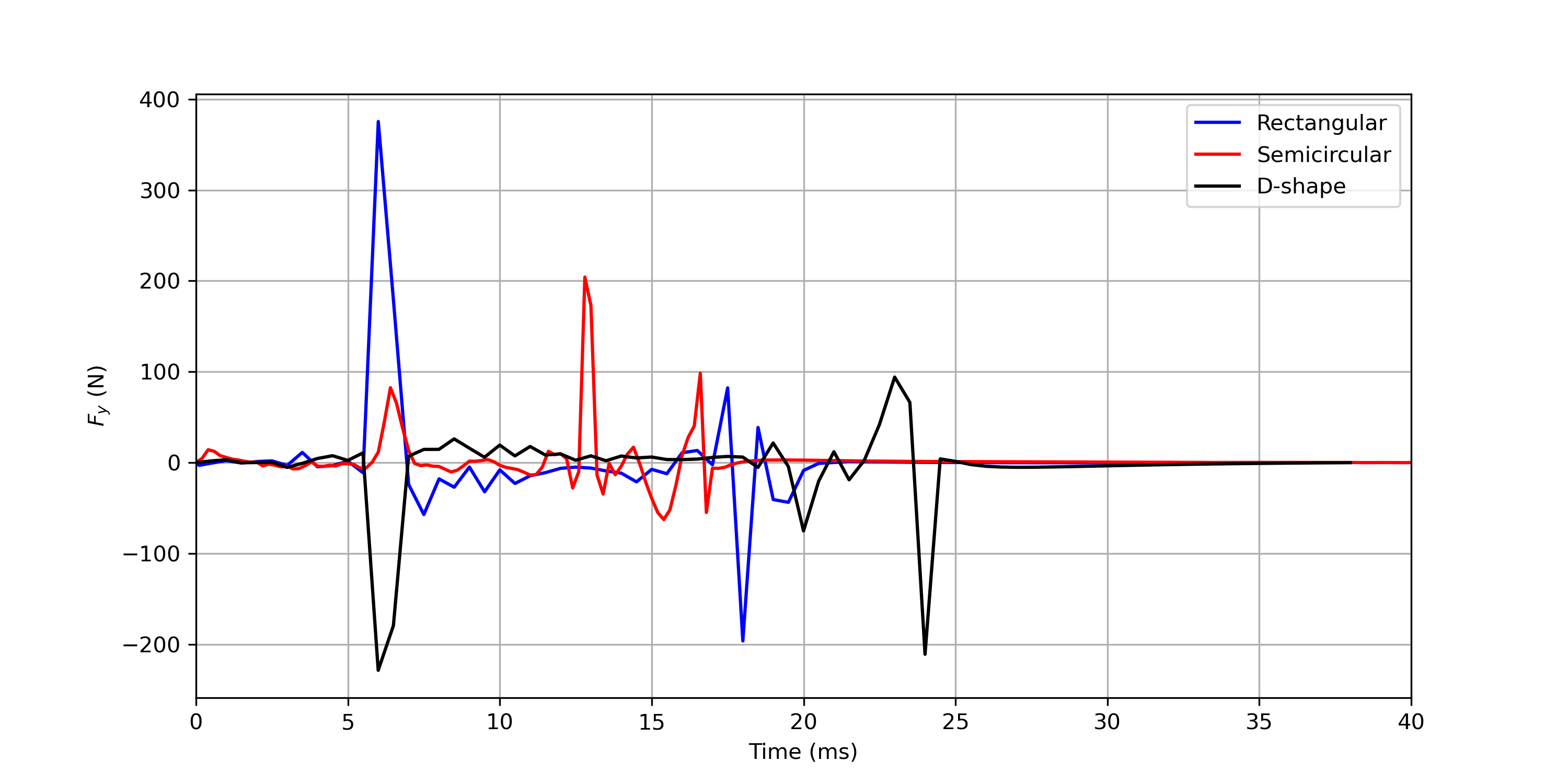}
		\label{Fy_vs_time}
	}
	
	\medskip
	
	\subfloat[The temporal evolution of $F_\mathrm{z}$.]{
		\includegraphics[width=0.55\linewidth]{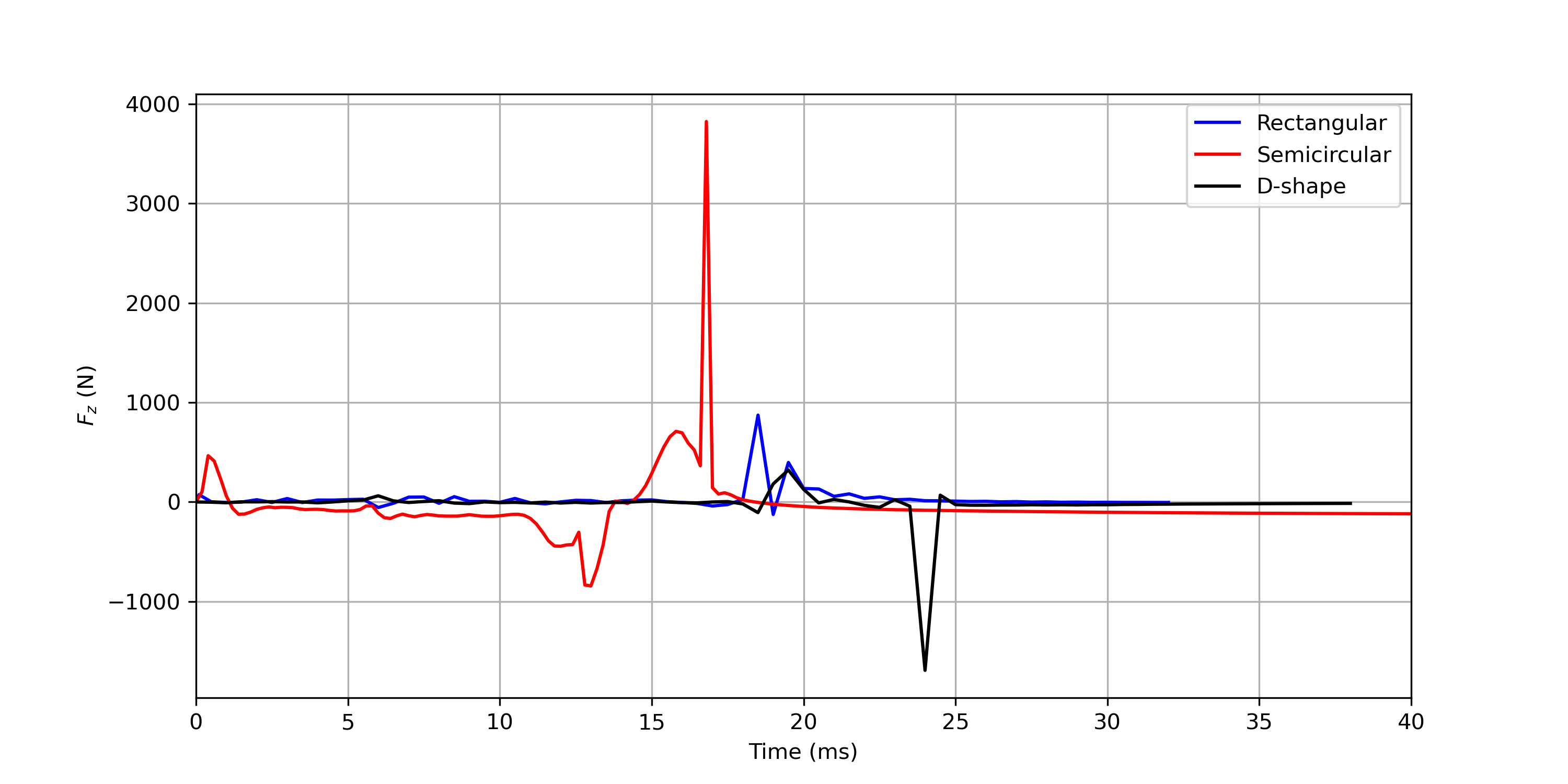}
		\label{Fz_vs_time}
	}
	\hfill
	\subfloat[The temporal evolution of $F_{\mathrm{total}}$.]{
		\includegraphics[width=0.55\linewidth]{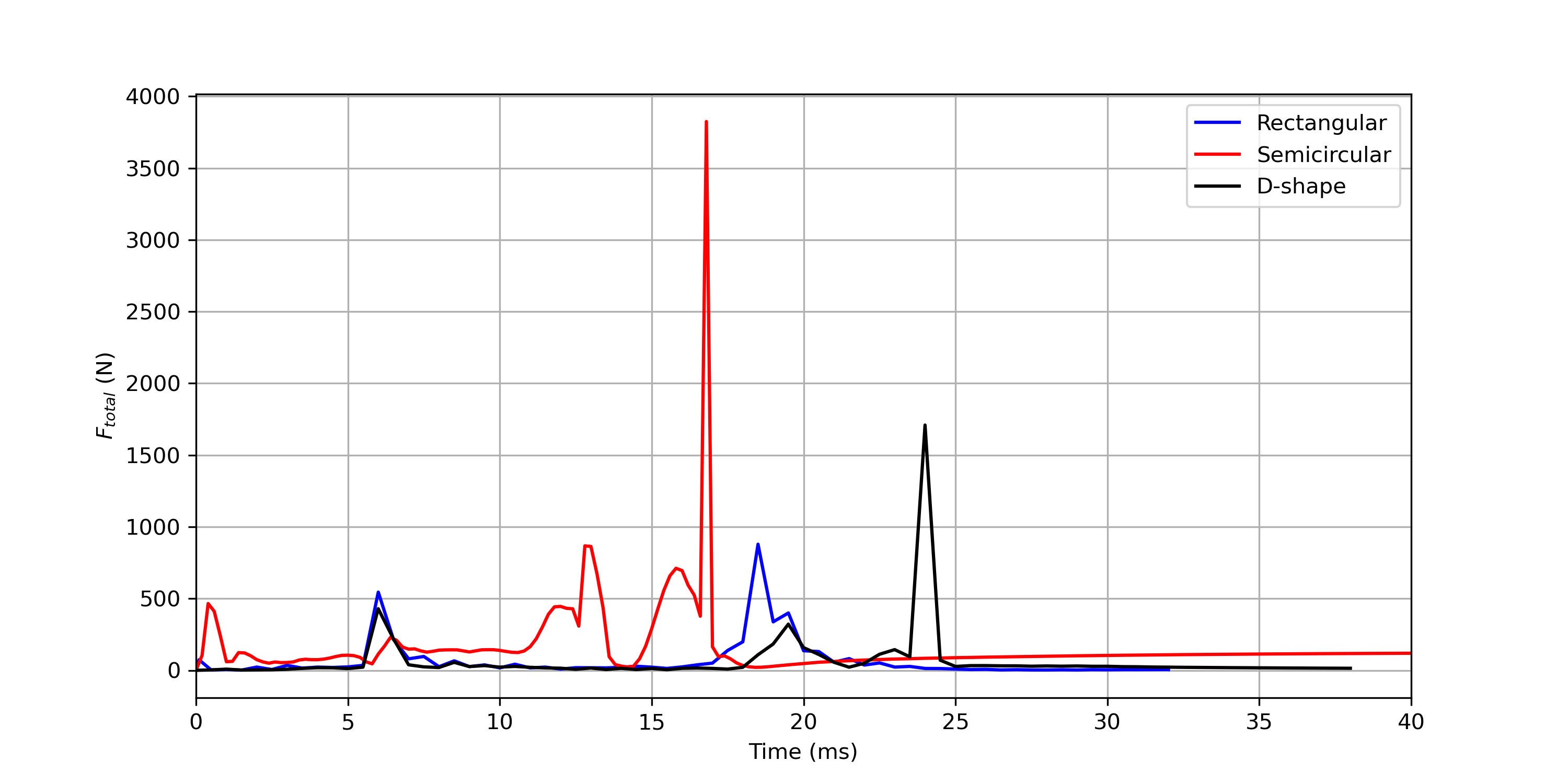}
		\label{Ftot_vs_time}
	}
	\caption{The temporal evolution of the wall-force components (a) $F_\mathrm{x}$, (b) $F_\mathrm{y}$, (c) $F_\mathrm{z}$, and the (d) total wall force magnitude $F_{\mathrm{total}}=\sqrt{F_{\mathrm{x}}^2+F_{\mathrm{y}}^2+F_{\mathrm{z}}^2}$ in the three-dimensional simulations for the three wall shapes.}
	\label{F_vs_time}
\end{figure}

Fig. \ref{F_vs_time} presents the temporal evolution of the total wall force magnitude $F_{\mathrm{total}}=\sqrt{F_{\mathrm{x}}^2+F_{\mathrm{y}}^2+F_{\mathrm{z}}^2}$ and its components $F_\mathrm{x}$, $F_\mathrm{y}$, $F_\mathrm{z}$ in the three-dimensional simulations for the three wall shapes. As shown in Fig. 9(d), the semicircular wall experiences the largest peak resultant force of approximately 3.825 kN at 16.8 ms, followed in magnitude by the D-shaped wall with a peak of approximately 1.709 kN at 24.0 ms and the rounded-rectangular wall with a peak of approximately 0.879 kN at 18.5 ms. The semicircular case exhibits several distinct force peaks before the principal maximum, whereas the D-shaped case develops a relatively sharp dominant peak during the final stage of the current decay. The principal force peaks occur in the same temporal order as the final rapid plasma-current decay shown in Fig. \ref{I_vs_time}.

A comparison between Figs. \ref{halocur_wall_inflow_3D} and \ref{Ftot_vs_time} shows a close temporal correspondence between the principal halo-current peaks and the maxima of the resultant wall force. For the semicircular and D-shaped walls, the two maxima occur at approximately 16.8 and 24.0 ms, respectively. For the rounded-rectangular wall, the principal force maximum occurs approximately 0.5 ms after the main halo-current peak.

The peak halo current and peak resultant force exhibit the same ordering among the three wall geometries, with the largest values obtained for the semicircular wall and the smallest for the rounded-rectangular wall. This correspondence suggests an important contribution of the plasma–wall current interaction to the development of electromagnetic loads during the final current decay. The magnitude of the resultant force also depends on the spatial distribution of the currents, the local magnetic field, and the cancellation of oppositely directed force contributions over the wall surface.


The relative contributions of the horizontal and vertical force components vary during the VDE. As shown in Figs. \ref{Fx_vs_time} and \ref{Fy_vs_time}, appreciable horizontal forces develop during the early growth of non-axisymmetric perturbations. In particular, the rounded-rectangular wall exhibits simultaneous peaks in $F_x$ and $F_y$ of approximately 390 and 380 N, respectively, at around 6 ms. These horizontal components account for most of the early resultant-force peak observed in Fig. \ref{Ftot_vs_time}. A similar early enhancement of the horizontal force is observed for the D-shaped wall.

During the final rapid current decay, the vertical force becomes the dominant contribution to the principal resultant-force peak for all three wall geometries. The semicircular and rounded-rectangular walls exhibit positive vertical force peaks, whereas the D-shaped wall develops a pronounced negative vertical force peak at approximately 24 ms. The difference in the sign of the dominant vertical force indicates a geometry-dependent response of the integrated electromagnetic loading during the nonlinear stage of the VDE.

\begin{figure}[htbp]
	\centering
	\includegraphics[width=1.0\linewidth]{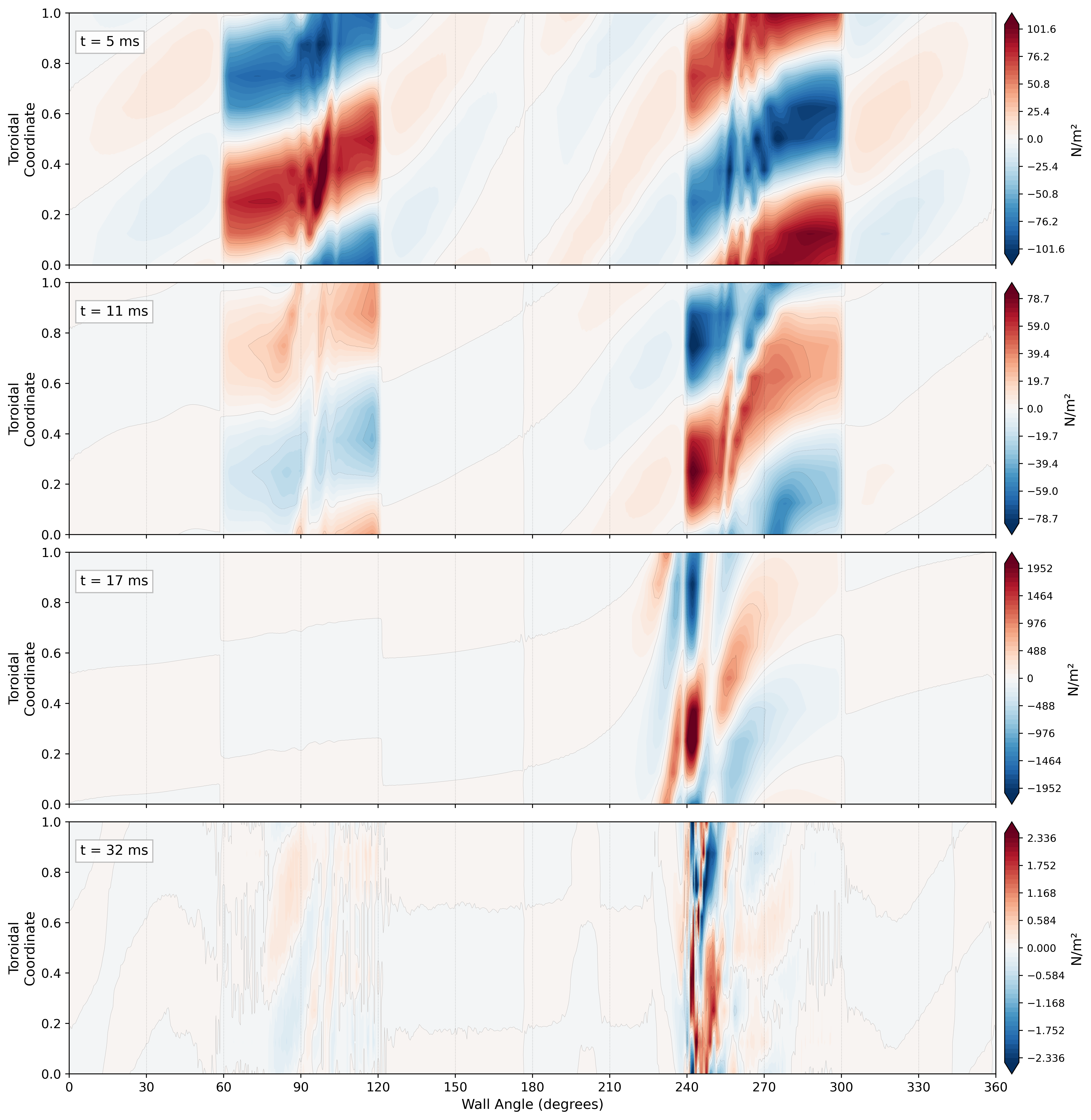}
	\caption{Poloidal and toroidal distributions of the vertical perturbed force density at selected time instants , t= (a) 5 ms, (b) 11 ms, (c) 17 ms, and (d) 32 ms for the rounded-rectangular wall, from top to bottom.}
	\label{Fz_selected_four_perturbations_rect}
\end{figure}
\begin{figure}[htbp]
	\centering
	\includegraphics[width=1.0\linewidth]{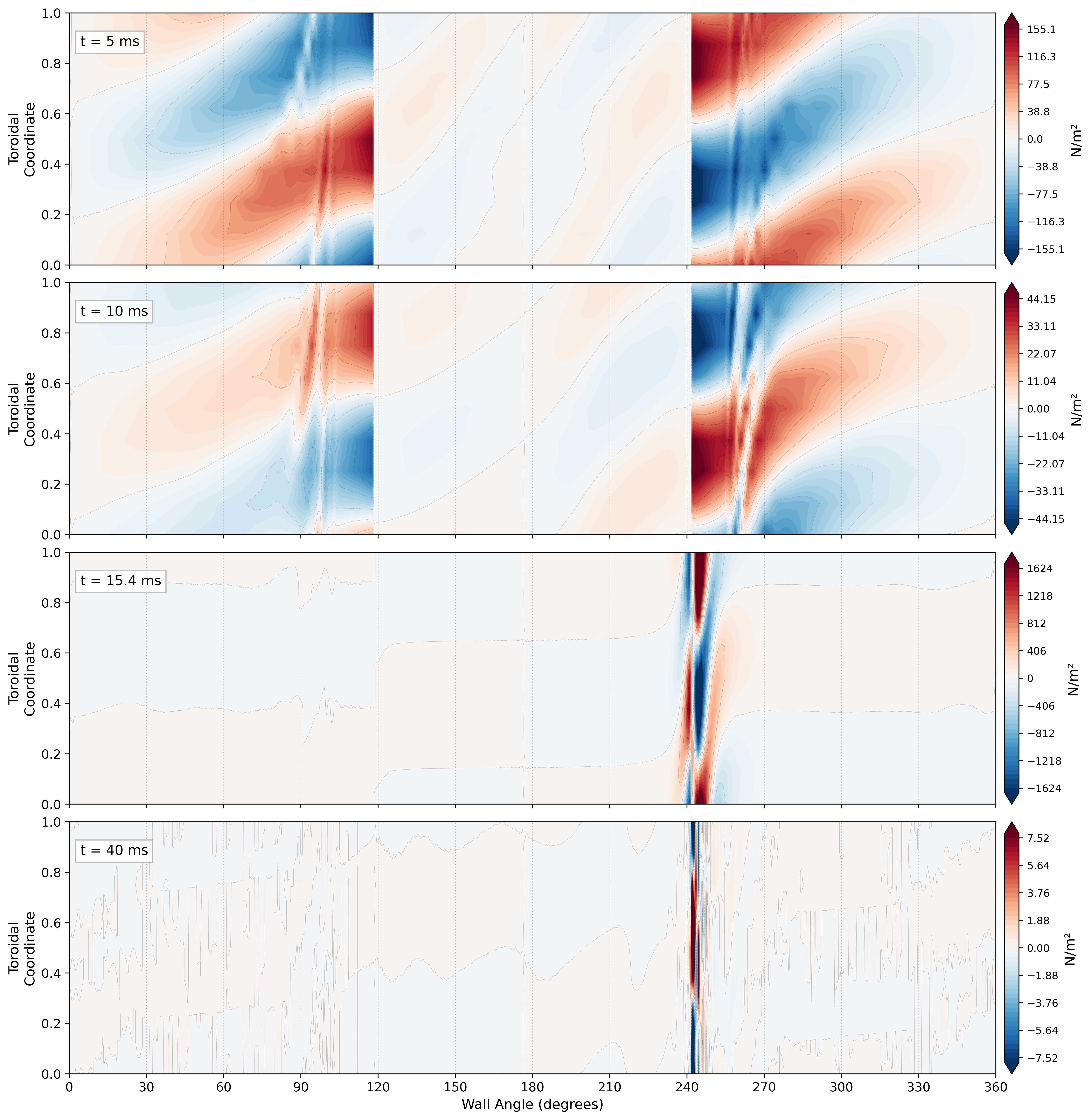}
	\caption{Poloidal and toroidal distributions of the vertical perturbed force density at selected time instants , t= (a) 5 ms, (b) 10 ms, (c) 15.4 ms, and (d) 40 ms for the semicircular wall, from top to bottom.}
	\label{Fz_selected_four_perturbations_cir}
\end{figure}
\begin{figure}[htbp]
	\centering
	\includegraphics[width=1.0\linewidth]{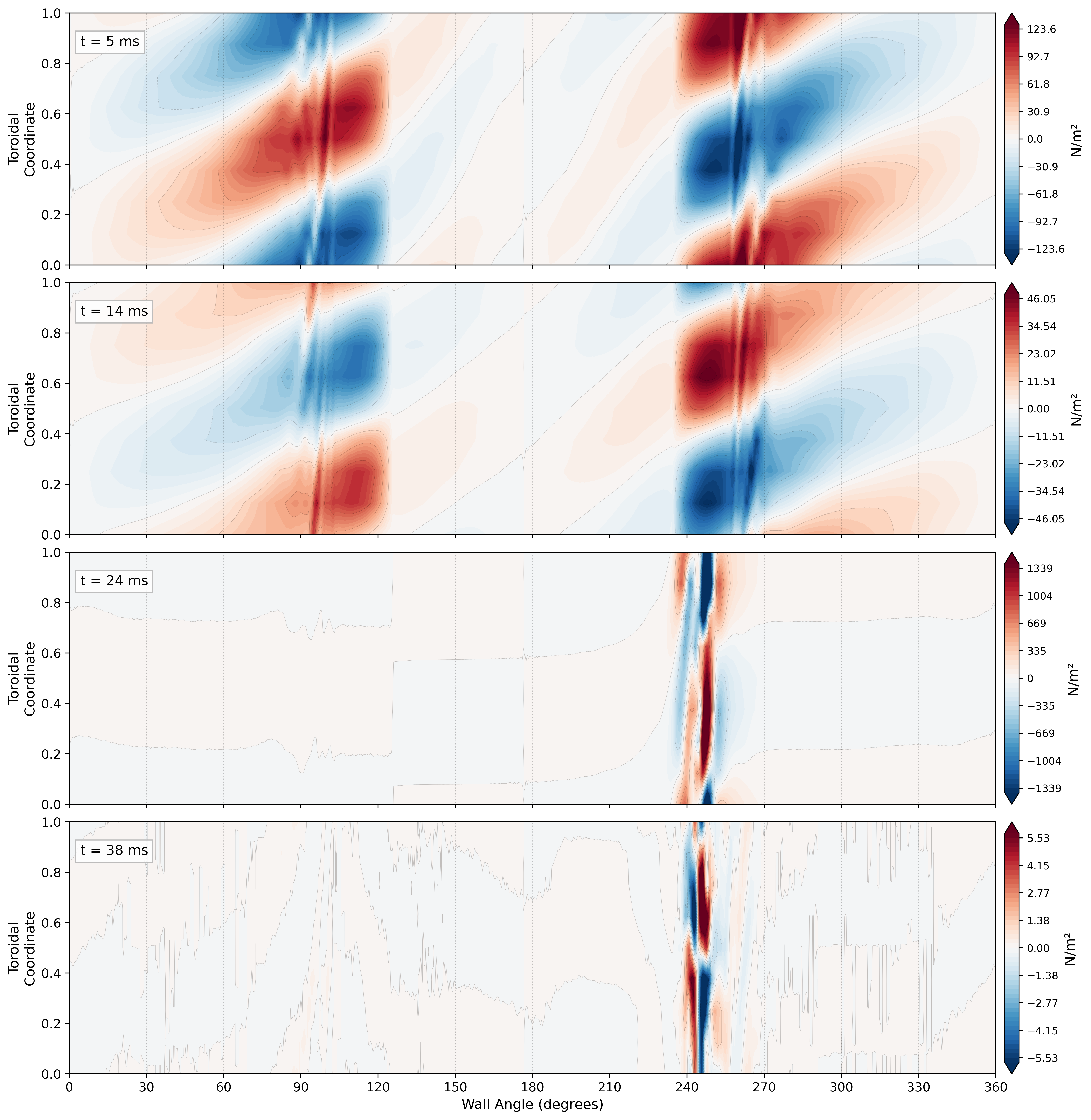}
	\caption{Poloidal and toroidal distributions of the vertical perturbed force density at selected time instants , t= (a) 5 ms, (b) 14 ms, (c) 24 ms, and (d) 38 ms for the D-shaped wall, from top to bottom.}
	\label{Fz_selected_four_perturbations_D}
\end{figure}

The spatial distribution of wall forces determines the degree of load concentration on local areas of the wall surface, which is crucial for local stress analysis in engineering design. Figs. \ref{Fz_selected_four_perturbations_rect}-\ref{Fz_selected_four_perturbations_D} present the poloidal and toroidal distributions of the vertical force density at four selected times for the rounded-rectangular, semicircular, and D-shaped walls, respectively. At $t=5$ ms, all three configurations exhibit two relatively broad regions of alternating positive and negative force density, located approximately around poloidal wall angles of $90^\circ$ and $270^\circ$. Pronounced toroidal variations and inclined spatial structures are already present at this stage, coinciding with the early growth of non-axisymmetric perturbations shown in Figs. 5 and 6.

As the VDE develops, the distribution becomes increasingly asymmetric in the poloidal direction. The dominant perturbations gradually concentrate near poloidal wall angles of approximately $240^\circ-250^\circ$, forming narrow bands with alternating positive and negative contributions along the toroidal direction. The adjacent regions of opposite sign indicate substantial spatial variations in the local vertical electromagnetic loading. Such contributions can partially cancel in the wall-integrated force while maintaining appreciable local force densities.


For the rounded-rectangular wall shown in Fig. \ref{Fz_selected_four_perturbations_rect}, the vertical force density exhibits two broad poloidal regions at 5 ms. At 11 ms, the perturbation is concentrated mainly between $240^\circ$ and $300^\circ$, while the contribution near $90^\circ$ becomes considerably weaker. At 17 ms, an intense and localized structure develops near $240^\circ-250^\circ$, with adjacent positive and negative regions distributed along the toroidal direction. By 32 ms, the perturbation amplitude has decreased substantially, leaving a weak and narrow residual structure near the same poloidal location.

For the semicircular wall shown in Fig. \ref{Fz_selected_four_perturbations_cir}, inclined positive and negative force-density structures are observed at 5 and 10 ms. At 15.4 ms, the perturbation becomes strongly localized within a narrow poloidal region near $245^\circ$, accompanied by a clear reversal of the force direction along the toroidal coordinate. This localized enhancement occurs earlier than in the other two wall configurations. At 40 ms, the force-density perturbation has decreased substantially, although a narrow residual band remains visible.

For the D-shaped wall shown in Fig. \ref{Fz_selected_four_perturbations_D}, relatively broad and toroidally varying structures persist at 5 and 14 ms. A pronounced concentration of the vertical force density develops at 24 ms near poloidal wall angles of approximately $240^\circ-250^\circ$, coinciding with the principal peaks of the halo current and resultant wall force. The distribution consists of narrow, adjacent regions of opposite sign. At 38 ms, the perturbation amplitude has decreased substantially, with weak localized structures remaining near the same poloidal location.

The vertical force-density perturbations become concentrated within a narrow poloidal region near $240^\circ-250^\circ$ in all three configurations. These localized structures are observed at 17.0, 15.4, and 24.0 ms in the selected snapshots for the rounded-rectangular, semicircular, and D-shaped walls, respectively. The adjacent regions of opposite sign indicate that substantial local force-density perturbations can coexist with a relatively small wall-integrated force.

\subsection{\label{sec:level34}Summary on Comparisons}

Tab. \ref{tab:wall_shape_summary} summarizes the characteristic times and electromagnetic loads for the three wall geometries. The initial growth of non-axisymmetric perturbations occurs at similar times in all three cases. The subsequent evolution differs considerably, with the rapid decay of non-axisymmetric mode energies occurring at about 17, 20, and 25 ms for the semicircular, rounded-rectangular, and D-shaped walls, respectively.

In the three-dimensional simulations, the peak halo current and resultant wall force follow the same ordering. Both quantities are largest for the semicircular wall and smallest for the rounded-rectangular wall. Their maxima coincide within the reported time resolution for the semicircular and D-shaped walls. For the rounded-rectangular wall, the resultant force reaches its maximum approximately 0.5 ms after the halo-current peak.

The local force-density distributions provide additional information on the spatial extent of the loading. In all three configurations, the vertical force-density perturbations become concentrated near poloidal wall angles of $240^\circ-250^\circ$. The positive and negative contributions within this region partially offset one another in the surface integral, making the resultant force alone insufficient to characterize the local loading. Among the selected time slices, the rounded-rectangular wall has the largest local force-density perturbation despite its relatively small resultant force. The D-shaped wall has the smallest sampled maximum, approximately 31\% below that of the rounded-rectangular wall.


\begin{table}[htbp]
	\centering
	\caption{Comparison of characteristic times and electromagnetic
		loads for the three wall geometries. All numerical values
		are approximate.}
	\label{tab:wall_shape_summary}
	
	\begingroup
	\footnotesize
	\setlength{\tabcolsep}{0.01\linewidth}
	
	\newcommand{\wallcell}[1]{%
		\parbox[c]{0.235\linewidth}{\centering #1\par}%
	}
	
	\begin{tabular}{@{}c c c c@{}}
		\toprule[1.2pt]
		
		\wallcell{\textbf{Quantity}}
		& \wallcell{\textbf{Rounded-rectangular wall}}
		& \wallcell{\textbf{Semicircular wall}}
		& \wallcell{\textbf{D-shaped wall}} \\
		
		\midrule[0.6pt]
		\addlinespace[6pt]
		
		\wallcell{Perturbation-decay time (3D) [ms]}
		& \wallcell{20}
		& \wallcell{17}
		& \wallcell{25} \\
		
		\addlinespace[12pt]
		
		\wallcell{Peak halo current (2D) [kA]}
		& \wallcell{28}
		& \wallcell{59}
		& \wallcell{10} \\
		
		\addlinespace[12pt]
		
		\wallcell{Peak halo current (3D) [kA]}
		& \wallcell{31}
		& \wallcell{253}
		& \wallcell{50} \\
		
		\addlinespace[12pt]

		\wallcell{Time of the peak halo current (3D) [ms]}
		& \wallcell{18.0}
		& \wallcell{16.8}
		& \wallcell{24.0} \\
		
		\addlinespace[12pt]
		
		\wallcell{Peak total wall force (3D) [kN]}
		& \wallcell{0.879}
		& \wallcell{3.825}
		& \wallcell{1.709} \\
		
		\addlinespace[12pt]
		
		\wallcell{Time of the total wall force peak (3D) [ms]}
		& \wallcell{18.5}
		& \wallcell{16.8}
		& \wallcell{24.0} \\
		
		\addlinespace[12pt]
		
		\wallcell{Sampled peak vertical force density
			(3D) [$\mathrm{N}/\mathrm{m}^{2}$]}
		& \wallcell{1952}
		& \wallcell{1624}
		& \wallcell{1339} \\
		
		\addlinespace[12pt]
		
		\wallcell{Time of the vertical force density peak (3D) [ms]}
		& \wallcell{17.0}
		& \wallcell{15.4}
		& \wallcell{24.0} \\
		
		\addlinespace[6pt]
		\bottomrule[1.2pt]
	\end{tabular}
	\endgroup
\end{table}

\section{\label{sec:level4}Conclusion}

Nonlinear resistive-MHD simulations with NIMROD have been performed to study the influence of wall geometry on free-drift VDEs in an EAST-based equilibrium. Three resistive-wall geometries with approximately equal enclosed areas were considered, each with axisymmetric and three-dimensional calculations.

The initial thermal-energy evolution and magnetic-axis motion are similar for the three wall geometries. During the nonlinear phase, the three-dimensional simulations show earlier thermal-energy loss, downward displacement, and plasma-current decay than the corresponding axisymmetric calculations. The $n_\phi=1$ mode dominates the late evolution of the non-axisymmetric perturbations. The rapid decrease in non-axisymmetric mode energies occurs at approximately 17 ms for the semicircular wall, 20 ms for the rounded-rectangular wall, and 25 ms for the D-shaped wall.

In the three-dimensional simulations, the semicircular wall produces the largest peak halo current and resultant wall force, reaching 253 kA and 3.825 kN, respectively. The corresponding values are 31 kA and 0.879 kN for the rounded-rectangular wall and 50 kA and 1.709 kN for the D-shaped wall. The principal force peaks occur within 0.5 ms of the corresponding halo-current maxima. Horizontal forces contribute appreciably during the initial growth of non-axisymmetric perturbations, while the vertical force dominates the main force peak in all three cases.
	
The vertical force-density perturbations develop narrow regions of opposite sign near poloidal wall angles of $240^\circ-250^\circ$. Their toroidal variation allows substantial local contributions to cancel in the wall-integrated force. The rounded-rectangular wall has the largest sampled vertical force-density perturbation of 1952 N/m², despite having the smallest peak resultant force. The corresponding values for the semicircular and D-shaped walls are 1624 and 1339 N/m², respectively. The difference in the ordering of the local and integrated loads illustrates the influence of wall geometry on load concentration.


The present calculations are restricted to a single EAST equilibrium, downward VDEs, and a simplified thin-wall model with uniform resistive-wall properties. The local force-density distributions are evaluated at selected times, which limits the comparison of maximum local loads over the full event. Further work will examine the sensitivity of the results to wall conductivity and equilibrium parameters and extend the calculations to more realistic vessel geometries.

\ack
We are grateful for the support from the NIMROD team. This work was supported by the National MCF Energy R\&D Program of China under Grant No. 2019YFE03050004, and the U.S. Department of Energy Grant Nos. DE-FG02-86ER53218. The computing work in this paper is supported by the Public Service Platform of High Performance Computing by Network and Computing Center of HUST.

\clearpage

%
%
%
%
%
%
%
%
%

\nocite{*}
\bibliographystyle{iopart-num}
\bibliography{references}
\clearpage


\clearpage


\clearpage


\clearpage

\clearpage

\end{document}